\documentclass[aps,prd,twocolumn,superscriptaddress,preprintnumbers,floatfix,nofootinbib,longbibliography]{revtex4-2}
\usepackage{hyperref}

\usepackage{blindtext}

\usepackage{mathtools,mathalfa,amssymb,amsmath,amsfonts,amsthm,bm}
\usepackage[T1]{fontenc}
\usepackage{tipa}
\usepackage{wasysym}
\usepackage{appendix}
\usepackage[normalem]{ulem}
\usepackage{calrsfs}
\usepackage{tikz}
\usetikzlibrary {decorations.pathmorphing}
\usepackage{graphicx}

\usepackage[font=small]{caption}
\usepackage{subcaption}
\usepackage{soul}
\usepackage[mathscr]{euscript}

\renewcommand{\d}{\mathrm{d}}

\newcounter{definition}
\definecolor{wuppergreen}{RGB}{137, 186, 23}

\newcommand{\pullback}[1]{\hbox{\lower0.5ex\hbox{${}_{\leftarrow}$}}\kern-1.9ex{#1}}
\newcommand{\pullbacklong}[1]{\hbox{\lower0.85ex\hbox{${}_{\longleftarrow}$}}\kern-3.0ex{#1}}
\newcommand{\pullbackllong}[1]{\hbox{\lower0.85ex\hbox{${}_{\longleftarrow\!\!-\!\!-\!\!-\!\!-}$}}\kern-6.4ex{#1}}

\newcommand{\beq}{\begin{equation}}
\newcommand{\eeq}{\end{equation}}
\newcommand{\bea}{\begin{eqnarray}}
\newcommand{\eea}{\end{eqnarray}}

\renewcommand{\d}{\mbox{d}}

\definecolor{wuppergreen}{RGB}{137, 186, 23}

\begin{document}

\title{Eikonal Resonances of Black Hole Binaries}

\author{Matteo Nanni}
\email{matteo.nanni@studenti.unipg.it}
 \affiliation{Dipartimento di Fisica e Geologia, Universit\`a di Perugia, I.N.F.N. Sezione di Perugia, \\ Via Pascoli, I-06123 Perugia, Italy}
\author{Marta Orselli}
\email{marta.orselli@unipg.it}
 \affiliation{Dipartimento di Fisica e Geologia, Universit\`a di Perugia, I.N.F.N. Sezione di Perugia, \\ Via Pascoli, I-06123 Perugia, Italy}
  \affiliation{Center of Gravity, Niels Bohr Institute, Copenhagen University,\\ Blegdamsvej 17, DK-2100 Copenhagen \O{}, Denmark}
\author{Ariadna Ribes Metidieri}
\email{Corresponding author: ariadna.metidieri@nbi.ku.dk}
 \affiliation{Center of Gravity, Niels Bohr Institute, Copenhagen University,\\ Blegdamsvej 17, DK-2100 Copenhagen \O{}, Denmark}
 

\begin{abstract}
The eikonal correspondence relates the properties of unstable closed photon orbits to the quasinornal modes of isolated black holes. As a first step towards   an extension of this to black-hole binaries during the pre-merger phase, we investigate a toy model  
of two extremally charged, equal mass, black holes described by the Majumdar-Papapetrou solution. 
In the regime of small separation between the two black holes, we derive analytically, through a perturbative expansion, the period and Lyapunov exponent of 
non-circular unstable periodic orbits enclosing both black holes. Using the semiclassical Birkhoff Normal Form  method, we compute the associated spectrum of eikonal resonances up to quadratic order in the black-hole separation, providing an explicit connection between the properties of non-circular periodic null geodesics and their eikonal resonances in a binary black-hole spacetime. 
Exploiting the hierarchy of length scales that  
emerges in the small-separation limit, 
we recover the same spectrum
from the leading-order WKB analysis of a neutral, massless scalar perturbation. The two methods complement each other and are instrumental in understanding the role of these resonances for binary systems.
Our results suggest that, within appropriate time regimes, the eikonal correspondence for certain families of periodic null orbits  might be able to capture the collective response  of black-hole binaries.
\end{abstract}
\maketitle

\section{Introduction}
The increasing number of gravitational-wave observations by the LIGO–Virgo–KAGRA collaboration~\cite{Authors:2026fov} has opened up new possibilities for investigating the strong-field dynamics of coalescing black-hole binaries. Future gravitational-wave detectors, such as Einstein Telescope, Cosmic Explorer and LISA, are expected to provide increasingly accurate information about the different stages of the coalescence, motivating a deeper theoretical understanding of the dynamical properties of binary black-hole spacetimes. 
After a binary black-hole merger, the final black hole relaxes towards a stationary state through the emission of gravitational radiation to infinity and its absorption by the horizon. 
During this stage, known as ringdown phase, one can use linear perturbation theory to describe the 
signal as a superposistion of 
the quasinormal modes (QNMs) of the resulting black hole. 

It has been shown in~\cite{Cardoso:2008bp} that, in the eikonal limit, there is a remarkable connection between black-hole QNMs and the properties of the unstable null geodesics of the black hole spacetime.  In this regime, the wavelength of the perturbation is much smaller than the characteristic curvature scale of the background, and wave propagation admits a geometric-optics interpretation. 

While a lot of work has been devoted to understanding the ringdown phase and QNM properties of the final black hole, much less is known about 
the possibility of identifying characteristic oscillation modes associated with the binary spacetime itself, rather than with its individual constituents or the final black hole. A particularly impelling question is therefore to understand whether a binary black-hole system can respond \emph{collectively} to an external perturbation and whether the corresponding characteristic frequencies encode information about the geometry of the binary as a whole. 

Previous studies suggest that a gravitationally bound pair of black holes, can respond to a perturbation as a single coupled system, exhibiting collective oscillation modes. 
Evidence for this 
was presented in~\cite{Bernard:2019nkv}, where the time evolution of a scalar perturbation was studied on an approximate background describing an inspiraling binary system of non-spinning black holes. The numerical analysis showed an early response associated with the individual black holes and a later damped oscillatory behavior interpreted as the collective response of the binary system.

Moreover, by investigating the properties of closed null geodesics in the binary spacetime,
Ref.~\cite{Bernard:2019nkv} argued for a possible extension of the correspondence between unstable photon orbits and QNMs to binary systems. 

This extension presents, however, several nontrivial challenges. Unlike the case of isolated spherically symmetric black holes, a binary geometry can admit several distinct families of periodic null orbits, some surrounding the individual black holes and others enclosing the binary as a whole~\cite{Cardoso:2008bp, Alonso:2007ts, Bernard:2019nkv, Chandrasekhar1989}. 
Furthermore, these trajectories are generally neither circular nor confined to a surface of constant radial coordinate. In the absence of the symmetries and integrability properties that characterize isolated  black holes, as in the case of Schwarzschild or Kerr black holes, the conventional methods employed to relate the properties of photon orbits to the eikonal QNM spectrum cannot be straightforwardly generalized.~\footnote{Previous study of the eikonal correspondence in less symmetric spacetimes or in the presence of tidal fields has been done in~\cite{Cardoso:2021qqu, Chen:2022, Giataganas:2026gkl}. The effects of external gravitational fields on the properties and structure of photon orbits have also been studied in Refs.~\cite{Shoom:2015slu, Shoom:2017ril, Grover:2018tbq, Camilloni:2023rra, Grilli:2024fds, Cocco:2026lkr}.}

The question we address in this paper is whether, despite these complications, the eikonal correspondence can  be extended to binary black-hole systems.  
To make the problem analytically tractable, we 
adopt a toy model consisting of two static black holes. Specifically, we consider the Majumdar–Papapetrou (MP) spacetime which is an exact solution of Einstein-Maxwell equations describing a static configuration of $N$ extremal Reissner-Nordstr\"om black holes in equilibrium, with electrostatic repulsion exactly balancing gravitational attraction. We restrict our analysis to $N=2$, corresponding to a binary black-hole system. 

The dynamics of null geodesics in the two-black-hole MP spacetime has been investigated in several works, both in the context of
chaotic photon dynamics~\cite{Alonso:2007ts, Yurtsever:1995, Shipley:2016}
and to characterize closed photon orbits and their timescales in the binary
spacetime~\cite{Assumpcao:2018bka}. 
Building on these investigations, in the present work we explore how the properties of such orbits can be used to determine the associated eikonal resonance frequencies.

While the MP solution, being static, cannot describe a merging black-hole binary system, it allows us to investigate some aspects of its resonant response without the additional complications arising from a dynamical background. 
Among the different families of periodic null geodesics admitted by the MP spacetime, we focus on those lying on the {\emph{meridian}} plane, namely the plane containing the symmetry axis of the binary configuration. Due to the axial symmetry of the background, null geodesics with vanishing azimuthal angular momentum remain confined to such a plane. In the geometric-optics limit, these trajectories are naturally associated with the $m = 0$ sector of a scalar perturbation. Since different azimuthal sectors decouple in the linear scalar equation, this is a consistent restriction for investigating a well-defined sector of the wave problem.  
Nevertheless, even within this sector, the geodesic equations are generally non-separable. 

More specifically, our analysis focuses primarily on the periodic meridian orbit that encloses both black holes, which we refer to as the $D$-orbit.~\footnote{Note that $D$ only labels the orbit and does not denote Petrov type-$D$ spacetime.}
This is because, unlike the periodic orbits surrounding the individual black holes,  the $D$-orbit probes the global geometry of the binary, making it a natural candidate for investigating its collective resonant response.

We focus on the limit of small
separation between the two black holes.  
In fact, in the limit of vanishing separation, the exterior geometry reduces to that of a single extremal Reissner-Nordstr\"om black hole with mass equal to the total mass of the binary, and the $D$-orbit reduces to its unstable circular photon orbit. This provides a suitable and well-defined starting point for 
a perturbative investigation of how  
the properties of the light ring and its associated resonances are modified by the finite distance between the two black holes.

We also investigate numerically the properties of the periodic orbits surrounding the individual black holes, establishing the emergence of a hierarchy of characteristic timescales between these trajectories and the $D$-orbit. This hierarchy will play an important role in the subsequent interpretation of the resonant response of the binary spacetime.~\footnote{A distinction between the prompt light-ring response and the global relaxation was discussed in Ref.~\cite{Cardoso:2021qqu} for tidally perturbed black holes.}

By means of a perturbative expansion around the extremal Reissner-Nordstr\"om limit, we derive analytical expressions for the trajectory, orbital period and Lyapunov exponent of the $D$-orbit. We subsequently compute the spectrum of eikonal resonances associated with this orbit, up to quadratic order in the separation between the two black holes. We do this by employing a semiclassical approach based on the Birkhoff Normal Form (BNF) of the effective Hamiltonian governing null-geodesic motion \cite{birkhoff1927dynamical,Gustavson1966}. The advantage of this approach is that it can be used also when the equations of motion are non-separable and it is therefore particularly suited to the case of non-circular periodic orbits in the MP spacetime.

We find that, to the perturbative order considered here, the real and imaginary parts of the resonance frequencies are determined by the orbital frequency and Lyapunov exponent of the $D$-orbit, respectively, in a similar way as for the light ring of a spherically symmetric black hole.

The identification of these resonances with the QNM frequencies of the binary spacetime is, however, not straightforward. In fact, while the former are determined by the properties of the underlying periodic null orbit, the latter are defined through a global boundary-value problem for wave perturbations, requiring purely outgoing radiation at infinity and purely ingoing radiation at each of the two  horizons.~\footnote{A study has recently appeared~\cite{Tang:2026jfw}, focusing on long-lived modes associated with stable null-geodesic trapping for equatorial orbits in the MP spacetime.} In particular, the presence of additional families of unstable periodic null orbits raises the question of whether the resonant response associated with the $D$-orbit can be investigated independently of the other unstable trapping regions of the spacetime.

To address this question, 
we study the propagation of a neutral, massless scalar field in the MP spacetime.
Exploiting the hierarchy of length scales that emerges in the small-separation limit, we decompose the spacetime into an outer region containing the $D$-orbit, an inner region containing the two horizons, and an intermediate buffer region in which the corresponding approximations overlap.  In the outer region, we show that the scalar perturbation is governed, at leading eikonal order and within a suitable perturbative regime, by an effective potential barrier whose height and curvature are determined by the orbital frequency and Lyapunov exponent of the $D$-orbit. Imposing outgoing behavior at infinity and an effective inward-propagating condition in the buffer region, the leading WKB calculation
reproduces the local resonance spectrum obtained using the BNF method.
This analysis also provides a physical interpretation of the quantum number introduced in the semiclassical quantization of the longitudinal action, identifying it with the dominant angular multipole of the scalar perturbation.

While a complete matching between the inner- and far-region solutions is beyond the scope of the present work, the properties of the null orbits reveal a hierarchy of characteristic dynamical timescales in the small-separation regime. 
In particular, the propagation time between the outer unstable trapping region associated with the $D$-orbit and the inner unstable trapping regions surrounding the individual black holes becomes parametrically large compared with the characteristic damping time of the $D$-orbit resonances. This suggests the existence of an intermediate-time regime in which the collective resonant response of the binary can be effectively described by the spectrum derived in this work, before the influence of possible reflections from the inner regions becomes appreciable.

Our analysis therefore suggests that, even in a spacetime admitting several distinct unstable trapping regions, the resonant response over a finite time interval may be governed predominantly by the properties of a single family of unstable periodic null orbits. In the configuration investigated here, the small-separation limit naturally selects the outer $D$-orbit as a candidate for describing an intermediate-time collective ringdown. This  
provides a possible generalization to black-hole binaries of the physical picture underlying the light-ring–QNM correspondence for isolated black holes, and might offer useful insight into the interpretation of wave propagation in more general binary black-hole geometries.

This work is organized as follows. 
In Sec.~\ref{sec:background}, we introduce the MP spacetime and review the main properties of periodic null geodesics in the meridian plane. In Sec.~\ref{sec:Math}, we introduce the mathematical framework employed in our analysis, namely Floquet theory and the BNF method, and present a numerical investigation of the orbital properties of the different families of periodic meridian orbits. Section~\ref{sec:smallsep} is devoted to the analytical computation of the orbital properties and eikonal resonances associated with the $D$-orbit in the small-separation limit. In Sec.~\ref{sec:QNMs}, we study the propagation of a neutral, massless scalar field in the small-separation regime. We recover the eikonal resonance spectrum of the $D$-orbit through a WKB analysis and discuss its connection with the QNM spectrum of the binary spacetime. 
Finally, in Sec.~\ref{sec:discussion}, we summarize our results and discuss their physical implications and possible extensions.

Throughout this work, we adopt geometrized units, $G = c = 1$, and the metric signature $(-, +, +, +)$.

\section{Background}
\label{sec:background}
In this section, we review the Majumdar--Papapetrou spacetime and its unstable periodic meridian null orbits, establishing the notation used throughout this work.

\subsection{Majumdar-Papapetrou spacetime}\label{subsec:MPintro}
The Majumdar-Papapetrou (MP) spacetime~\cite{Majumdar:1947,Papapetrou:1945,Hartle:1972ya} is an exact solution of the Einstein-Maxwell equations describing a static configuration of $N$ charged black holes, whose masses $M_i$ and 
charges $Q_i$ satisfy $|Q_i|=M_i$ for $i=1,\ldots,N$. 
The gravitational attraction between the black holes is then exactly balanced by their electrostatic repulsion, allowing them to be in equilibrium at arbitrary separations. This provides a useful setting for studying null geodesics and wave propagation in a binary black-hole geometry without the additional complications associated with a dynamical spacetime.

In this work, we consider an axisymmetric configuration with two equal mass black holes, i.e., $M_1=M_2=M$ and $Q_1=Q_2 = M$, both located along the $z$-axis at the coordinate locations $(\rho\,,z) = (0\,,\pm a)$.  The line element in isotropic quasi-cylindrical coordinates $\{t\,,\rho\,,z\,,\phi\}$ is written as 
\begin{equation}\label{eq:Line-Element-MP-cylindric}
    \d s^2 = -U^{-2}(\rho\,,z) \d t^2 + U^2(\rho\,,z) (\d\rho^2+\d z^2 + \rho
    ^2\d\phi^2)\,.
\end{equation} In these coordinates, the two degenerate horizons are represented by coordinate punctures at $z=\pm a$, although their physical areas remain finite. The function $U(\rho\,,z)$ is a solution of the flat-space Laplacian $\nabla^2 U=0$ away from the black hole horizons, and takes the explicit form 
\begin{equation}
\label{eq:pot}
    U(\rho,z)=1+\frac{M}{\sqrt{\rho^2+(z-a)^2}}+\frac{M}{\sqrt{\rho^2+(z+a)^2}}\,.
\end{equation}
 This configuration is reflection symmetric along the equatorial plane $z\to-z$, and the coordinate separation between the two black holes is given by $d = 2a$. The spacetime ADM mass is $2M$~\cite{Assumpcao:2018bka}. 

 For later convenience, we introduce isotropic spherical coordinates in the usual way $\rho=r\sin\theta$ and $z=r\cos\theta$. In these coordinates, the potential becomes
\begin{equation} \label{eq:potential-shp}
U(r,\theta)=1+ \frac{M}{\sqrt{r^2+a^2-2ar\cos\theta}}+\frac{M}{\sqrt{r^2+a^2+2ar\cos\theta}}.
\end{equation}

In the limit $a\to 0$ at fixed $r>0$ the two disconnected horizons are replaced by a single horizon in the isotropic coordinate $r=0$, and the potential reduces to 
\begin{equation}\label{eq:U-RN}
   U_0\equiv \lim_{a\to 0} U=1+\frac{2M}{r}\,.
\end{equation} 
The corresponding metric is that of an extremal Reissner-Nordstr\"om black hole of mass $2M$ expressed in isotropic coordinates.

For finite separation, the MP potential in Eq.~\eqref{eq:potential-shp} admits two different multipolar expansions, for $|r/a|\gtrless1$. Introducing the dimensionless separation parameter
\begin{equation}\label{eq:epsilon-def}
    \epsilon\equiv\left(\frac{a}{M}\right)^2\,,
\end{equation} the expansions in the outer $r>a$ and inner $r<a$ regions take the forms
\begin{subequations}\label{eq:U}
    \begin{align}\label{eq:U:outer}
        U &= 1+\frac{2M}{r} + 2\sum_{l=1}^\infty \epsilon^l \left(\frac{M}{r}\right)^{2l+1} P_{2l}(\cos\theta) \quad ,\,\left|\frac{r}{a}\right|>1\\\label{eq:U:inner}
        & =1+\frac{2}{\sqrt{\epsilon}} +2\sum_{l=1}^\infty \epsilon^{-l-\frac{1}{2}}\left(\frac{r}{M}\right)^{2l} P_{2l}(\cos\theta) \quad, \left|\frac{r}{a}\right|<1 \,.
    \end{align} 
\end{subequations} 
The reflection symmetry of the binary $z\to-z$ ensures that only even multipoles contribute. 

In the outer region $r>a$, the leading contribution is the monopolar field associated with the total mass $2M$ of the extremal Reissner-Nordstr\"om black hole, while the higher multipoles encode the deviations from spherical symmetry due to the structure of the binary. These multipolar corrections decay with the distance to the binary. Larger separations between the two black holes imply that higher multipolar terms also contribute significantly. 

In contrast, the inner expansion describes the field generated in the region $r<a$ between the two black holes. Its leading $r$-dependent contribution is quadrupolar and can be interpreted as an external tidal field.

\subsection{Meridian null orbits}
\label{subsec:Meridian-orbits}
Since the MP spacetime is static and axisymmetric, we have two conserved constants of motion 
\begin{subequations} \label{eq:p-conserved}
    \begin{align}\label{eq:p-conserved:E}
p_t&=-U^{-2}\dot{t}\equiv -E \,,\\\label{eq:p-conserved:L}
p_\phi&=U^2\rho^2\dot{\phi}\equiv L\,,
\end{align}
\end{subequations}
 which are the energy and axial angular momentum of the orbit. Given the symmetries of the binary system, we can focus on the meridian orbits, which have constant $\phi=0$,~\footnote{
 For $\phi=0$ we only consider a half-plane. To describe the entire plane we allow the $\rho$ coordinate to take on negative values.
 } i.e., we focus on orbits with vanishing angular momentum $L=0$. These orbits remain confined in the meridian plane.

The Lagrangian for a massless particle in meridian geodesic motion in the MP spacetime is 
\begin{equation}
    \mathcal{L}^{\text{MP}}=\frac{1}{2}\left[-\frac{\dot{t}^2}{U^2}+U^2(\dot{\rho}^2+\dot{z}^2)\right]=0\,,
\end{equation} where the dot denotes differentiation with respect to an affine parameter $\tau$. 

Null geodesics satisfy the constraint equation
\begin{equation}
    \dot{\rho}^2+\dot{z}^2=\frac{\dot{t}^2}{U^4}=E^2\,,
\end{equation} where we have used the energy definition in Eq.~\eqref{eq:p-conserved:E}. Using the Euler-Lagrange equations we obtain a system of two coupled ordinary differential equations for the $\rho$ and $z$ coordinates 
\begin{subequations}\label{eq:Euler-Lagrange-MP}
    \begin{align}
    \Ddot{\rho}+\frac{2\dot{\rho}\dot{z}\partial_zU-\left(E^2+\dot{z}^2-\dot{\rho}^2\right)\partial_\rho U}{U}&=0\,,\label{eulerlagrho}\\
    \Ddot{z}+\frac{2\dot{\rho}\dot{z}\partial_\rho U-\left(E^2-\dot{z}^2+\dot{\rho}^2\right)\partial_z U}{U}&=0\,.\label{eulerlagz}
\end{align}
\end{subequations}These equations can be rewritten in a more compact form in terms of an effective potential using the parametrization $\d s/\d\tau = U^{-2}$
\begin{equation}
    \frac{\d^2\rho }{\d s^2} = -\partial_\rho V_{\text{eff}}\,,\quad \frac{\d^2 z }{\d s^2} = -\partial_z V_{\text{eff}}
\end{equation} with
\begin{equation}\label{eq:Veff-null-geodesics}
    V_{\text{eff}} (\rho\,,z) = \frac{E^2}{2} (1-U^4)\,, 
\end{equation} where the additive constant has been chosen so that the effective potential vanishes at spatial infinity. 
Unlike the Schwarzschild, Kerr, or Reissner-Nordstr\"om  spacetimes, where additional conserved quantities ensure the complete integrability of geodesic motion, the MP spacetime does not generically admit an analogous separation of the geodesic equations. The $\rho$ and $z$ (or equivalently $r$ and $\theta$) dynamics remain coupled, even when restricting the motion to a meridian plane. Indeed, previous studies have shown that null-geodesic motion in the MP binary can exhibit chaotic behavior, reflecting the nonintegrability of the system~\cite{Yurtsever:1995,Shipley:2016}. Consequently, the usual separation-based methods for determining null orbits cannot be directly applied, and we instead solve Eqs.~\eqref{eq:Euler-Lagrange-MP} numerically.

\begin{figure}
\centering
    \includegraphics[width=0.9\linewidth]{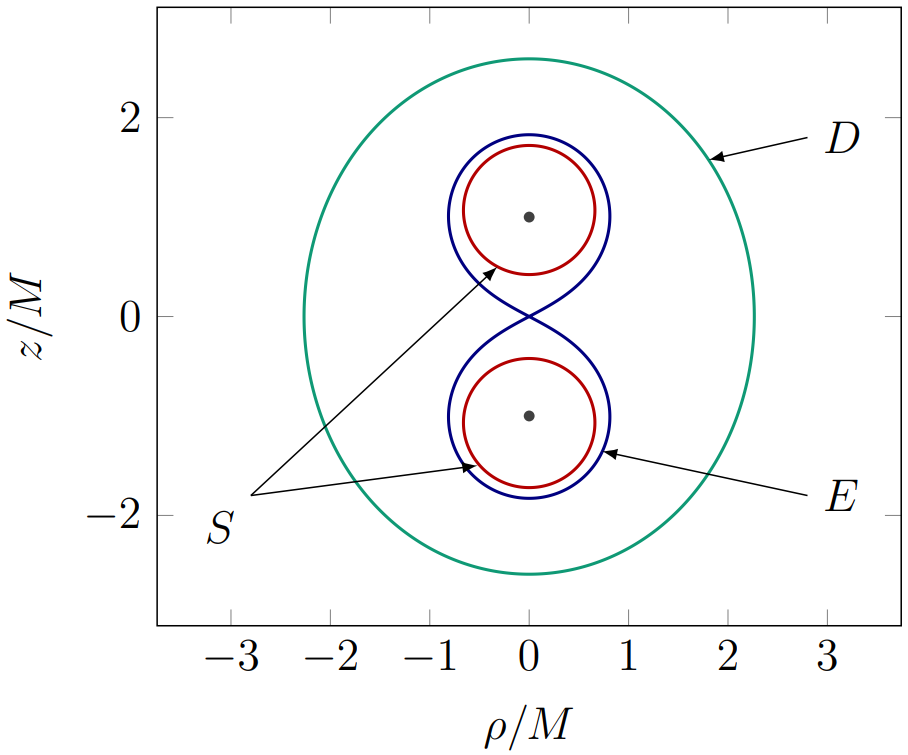}
    \caption{Null periodic orbits on the meridian plane in MP spacetime for $a/M=1$. The black dots represent the two black holes. The global ellipse-shaped orbit encircling both black holes is labeled as type $D$, the ellipse-shaped orbit encircling each individual black holes as type $S$, and the 8-shaped orbit as type $E$.}
    \label{fig:MPorbits_a_1}
\end{figure}

\begin{figure}
\centering
    \includegraphics[width=0.9\linewidth]{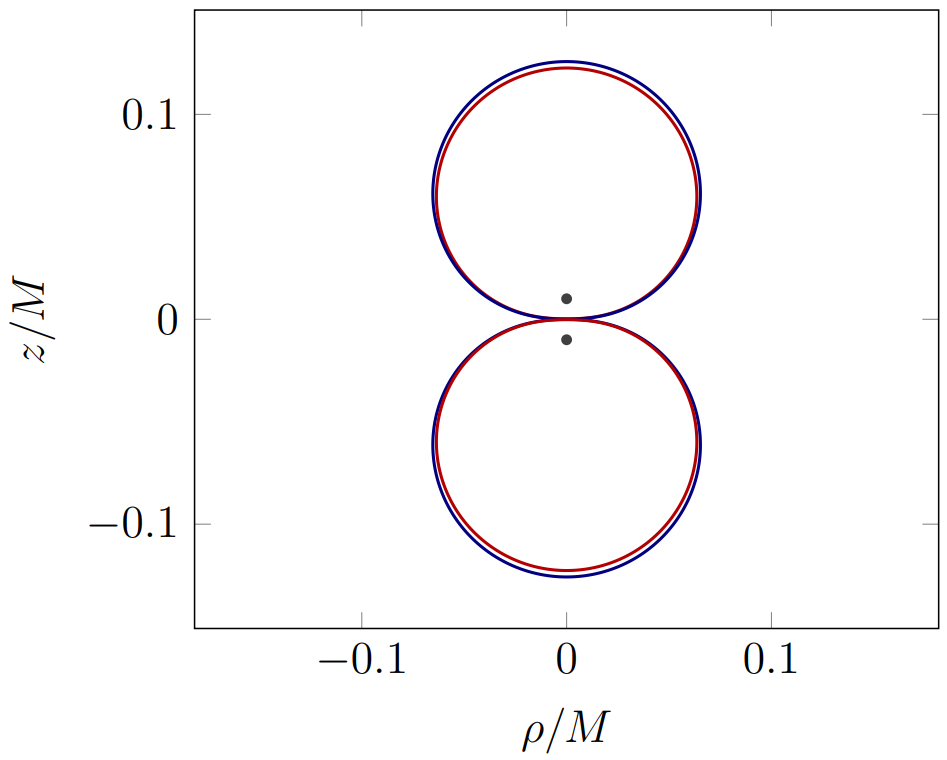}
    \caption{$S$- and $E$- orbits on the meridian plane in MP spacetime for $a/M=0.01$. The black dots represent the two black holes.}
    \label{fig:MPorbits_a_001_zoom}
\end{figure}

Following Refs.~\cite{Contopoulos:1991,Assumpcao:2018bka,Alonso:2007ts} we numerically integrate Eq.~\eqref{eq:Euler-Lagrange-MP} using a shooting technique to identify periodic null geodesics in the meridian plane. We introduce dimensionless coordinates $\{t^\prime\,,\rho^\prime\,,z^\prime\} = \{t/M\,,\rho/M\,,z/M\}$, and the dimensionless separation $a^\prime = a/M$. The affine parameter can be rescaled to set $E=1$, and we consider the  initial conditions
\begin{subequations}\label{eq:Euler-Lagrange-initial-conditions}
    \begin{align}
    \rho(0)&=0\,,\quad\dot{\rho}(0)=E\,,\\
    z(0)&=z_0\,,\quad\dot{z}(0)=0\,,
\end{align}suitable for our shooting method to find closed orbits. 
\end{subequations} 
Previous numerical investigations have identified three fundamental classes of unstable closed null orbits  in the meridian plane~\cite{Alonso:2007ts,Assumpcao:2018bka}: the \emph{``Double''} $D$-orbit, a global closed trajectory enclosing both black holes; the \emph{``Single''} $S$-orbits, two reflection-related trajectories each enclosing one black hole; and the \emph{``Eight''} $E$-orbit, a figure-eight trajectory winding around both black holes
. These orbit families are illustrated in Fig.~\ref{fig:MPorbits_a_1} for $a/M=1$. In Fig.~\ref{fig:MPorbits_a_001_zoom}, we show the $E$ and $S$ orbits for $a/M=0.01$, as they become increasingly undistinguishable for small separations
. Numerical evidence suggests that all three families persist for arbitrary non-zero separations~\cite{Assumpcao:2018bka}, although their geometrical properties change significantly with $a/M$.  

\begin{figure*}[t]
\centering
\begin{subfigure}{.42\textwidth}
    \centering
\includegraphics[width=0.75\textwidth]{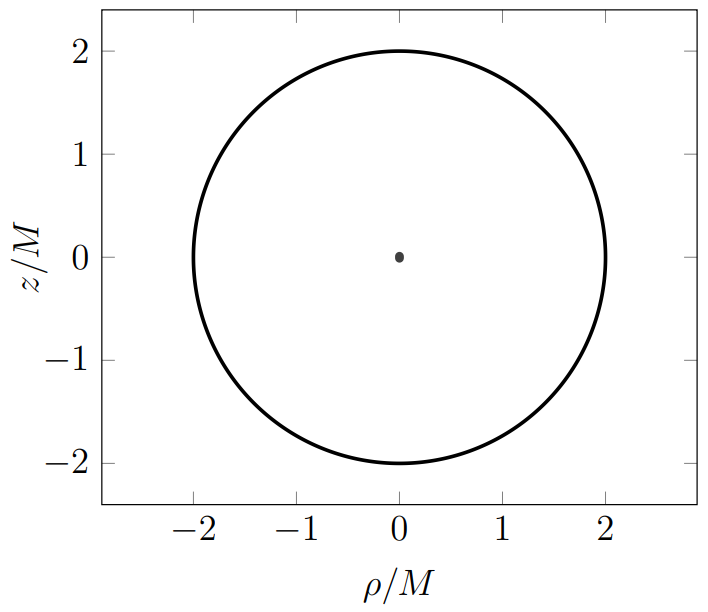}
    \caption{$a/M=0.01$}
    \label{fig:Dorbit001}
\end{subfigure}~\begin{subfigure}{.42\textwidth}
    \centering
\includegraphics[width=0.75\textwidth]{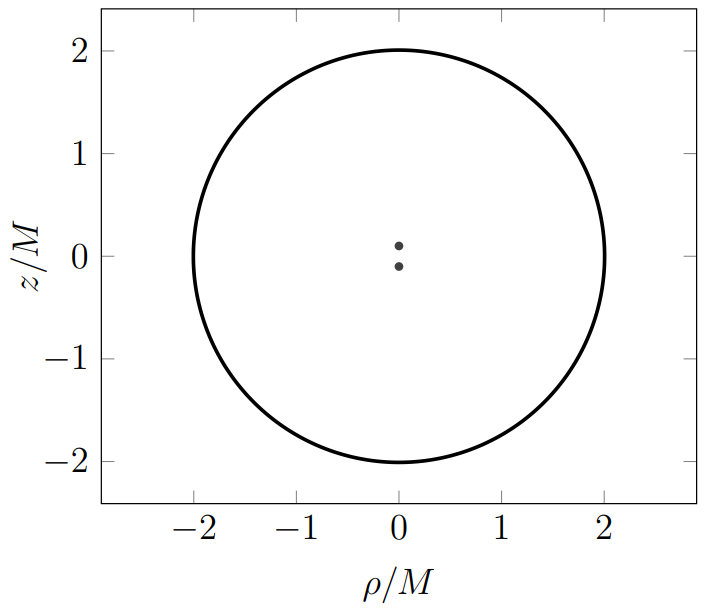}
    \caption{$a/M=0.1$}
    \label{fig:Dorbit01}
\end{subfigure}\\
\begin{subfigure}{.42\textwidth}
    \centering
\includegraphics[width=0.75\textwidth]{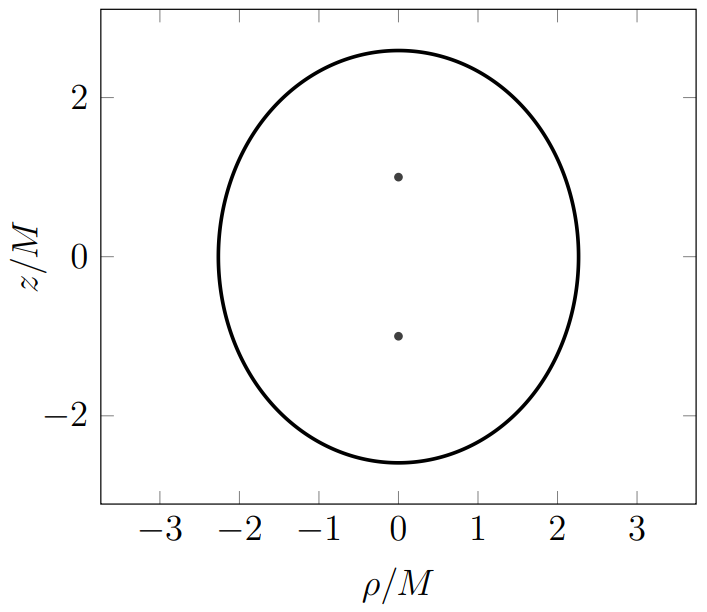}
    \caption{$a/M=1$}
    \label{fig:Dorbit1}
\end{subfigure}~\begin{subfigure}{.42\textwidth}
    \centering
\includegraphics[width=0.75\textwidth]{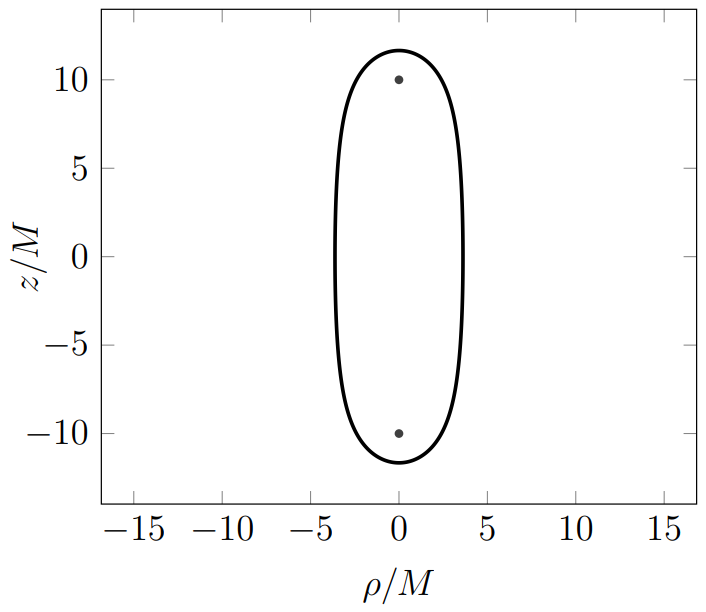}
    \caption{$a/M=10$}
    \label{fig:Dorbit10}
\end{subfigure}
    \caption{The $D$-orbit for four different values of $a/M$. For small separations, the $D$-orbit is quasi-circular, while for large values of $a/M$ it  becomes elongated, with two almost-straight segments connecting two semi-circle-like segments around apoapsis. }
    \label{fig:Dorbits}
\end{figure*}

 In this work, we focus on the $D$-orbit, which encloses both black holes and probes the global geometry of the binary system. This family is particularly interesting because, in the limit $a\to0$, it reduces to the circular photon orbit of a single extremal Reissner–Nordstr\"om black hole of mass $2M$. For finite separation, however, the orbit is no longer circular, and its stability must be characterized using the dynamics of perturbations around a periodic trajectory. The $D$-orbit therefore provides a natural setting in which to investigate how the familiar light-ring instability of isolated black holes generalizes to binary geometries, and to explore its implications for eikonal resonances.
 Fig.~\ref{fig:Dorbits}  illustrates the dependence of the $D$-orbit on the black hole separation $a/M$. 

\section{Mathematical methods for unstable null periodic orbits}
\label{sec:Math}
QNMs represent the resonant response of open systems, which dissipate energy through some of their boundaries~\cite{Kokkotas:1999bd,Berti:2009kk}. These systems are characterized by having ``quasi''-normal ringing modes, which decay in time due to this dissipation. As a result, their characteristic frequencies are complex. Perturbed single black hole spacetimes (like Schwarzschild, Reissner-Nordstr\"om, and Kerr) 
dissipate energy as gravitational waves are absorbed by the black hole horizon and travel to future null infinity, giving rise to a damped ringing response. 

Mathematically, these gravitational QNM frequencies are obtained from the linearized Einstein equations about a stationary black-hole background, subject to radiative boundary conditions. 
For Schwarzschild, decomposition into spherical harmonics and Fourier modes reduces the perturbation equations to a radial Schr\"odinger-like master equation of the form~\cite{Regge:1957td,Zerilli:1970se} 
\begin{equation}\label{eq:wave-equation-Sch}
    \frac{\d^2 \psi}{\d r_*^2}+(\omega^2-V(r_*)) \psi = 0\,, 
\end{equation} where 
$r_*$ is the tortoise coordinate and $V$ is the effective potential for the chosen perturbation sector. 

The QNM frequencies are obtained by imposing global boundary conditions. With the time dependence $e^{-i\omega t}$, these radiative boundary conditions require purely ingoing waves on the future horizon and purely outgoing waves at future null infinity~\cite{Chandrasekhar:1985kt}
\begin{align}
     \psi\sim e^{-i\omega r_*}
    \quad\text{as }r_*\to-\infty\,,\\
    \psi\sim e^{+i\omega r_*}
    \quad\text{as }r_*\to+\infty\,.
\end{align}
These boundary conditions select a countable, discrete set of complex frequencies, which  
we denote as $\omega^\text{QNM}_{l mn}$, where $l$ and $m$ label the angular harmonics, and 
$n$ labels the overtones in order of decreasing damping time. 

Several numerical~\cite{Chandrasekhar:1975zza} and semi-analytic~\cite{Leaver:1986vnb,Leaver:1986gd} techniques exist to compute the QNM frequencies. The eikonal limit is particularly useful because it provides a physical and geometric interpretation of part of this spectrum, for which one can obtain analytic expressions. In the eikonal limit, for which $l\gg1$ for fixed $n$, the wavelength is
short compared with the background curvature scale, and WKB methods yield asymptotic expressions for the QNM frequencies~\cite{SchutzWill,IyerWill1,IyerWill2}.

Eikonal resonances are associated with wave propagation near the orbit. In Schwarzschild, the leading angular contribution to the wave potential has its maximum at the unstable photon sphere, so one can relate the wave-propagation properties near this orbit, i.e. its eikonal resonances,  with the QNM frequencies~\cite{osti_4677534,Cardoso:2008bp,Dolan:2009nk}
\begin{equation} \label{eq:eikonal-frequencies-schw}
    \omega^{\text{Sch}\,,\mathrm{QNM}}_{l n}
    =
    \left(l+\frac12\right)\Omega_{\mathrm{LR}}
    -i\left(n+\frac12\right)\lambda_{\mathrm{LR}}
    +O(l^{-1})\,,
\end{equation} where $\Omega_{\mathrm{LR}}$ is the light ring orbital frequency and $\lambda_{\mathrm{LR}}$ is the radial Lyapunov exponent, both measured with respect to the asymptotically normalized coordinate time. The real part describes phase accumulation around the orbit, while the imaginary part is related to the instability of nearby rays. Hence, the QNM frequencies in the eikonal limit agree asymptotically with the eikonal resonances of the photon sphere, which  describe wave propagation near the corresponding unstably trapped trajectories.  Due to the spherical symmetry of the Schwarzschild background, the eikonal frequencies in Eq.~\eqref{eq:eikonal-frequencies-schw} are independent of $m$. An analogous correspondence exists for Reissner-Nordstr\"om~\cite{Ferrari:1984zz,Onozawa:1995vu,Kokkotas:1999bd,Decanini:2010fz}, and for Kerr, which involves spherical photon orbits and their polar and azimuthal motion~\cite{Dolan:2010wr,Yang:2012he}.
 In this work, we study the eikonal resonances associated with the type-$D$ unstable periodic meridian null orbits of the MP geometry introduced in Sec.~\ref{subsec:Meridian-orbits}. 
In Sec.~\ref{sec:QNMs}, we discuss their possible connection with the 
QNM frequency spectrum in a certain time regime, including the role of the radiative boundary conditions in analogy with the procedure outlined above. 

Throughout this section, we consider the three orbit families $S$, $E$, and $D$ reviewed in Sec.~\ref{subsec:Meridian-orbits}. Their analysis requires extending the techniques  commonly used for Schwarzschild
, Reissner-Nordstr\"om, 
and Kerr, since (i) the meridional geodesic equations are generally non-separable (see Eq.~\eqref{eq:Veff-null-geodesics}) and (ii) the periodic trajectories generally have a varying radius, i.e., they are not ``spherical''. We use Floquet theory in Sec.~\ref{subsec:Floquet} to determine their transverse stability and extract the corresponding Lyapunov exponents, which we compute numerically for the $S$, $E$, and $D$ families.  In Sec.~\ref{subsec:BNF}, we introduce the BNF method, which we will employ in Sec.~\ref{sec:Eikonal-resonance-type D-small eps} to compute 
the eikonal resonances associated with the $D$-orbit.

\subsection{Floquet multipliers and the Lyapunov exponent}
\label{subsec:Floquet}
In the following, we obtain the orbital frequency and Lyapunov exponent of a periodic unstable null geodesic orbit.  
 We define the fundamental orbital frequency by
\begin{equation}
    \Omega=\frac{2\pi}{T}\,.
    \label{eq:orbital-frequency}
\end{equation}
For a deformed periodic orbit $\gamma$, $\Omega$ measures the frequency of a complete circuit. The coordinate period $T$ for a null orbit is obtained by integrating the coordinate time over one cycle
\begin{equation}
    T=\oint_\gamma \d t\,.
\end{equation}

To define the Lyapunov exponent for periodic orbits, we start by describing geodesic motion by an autonomous system~\cite{Carpintero_2020}
\begin{equation}
    \frac{d\mathbf{X}}{dt}=\mathbf{h}_t(\mathbf{X}),
    \label{eq:eom}
\end{equation}
where
\begin{equation}
\label{eq:mathbfX}
    \mathbf{X}=
    \begin{pmatrix}
        \mathbf{p}\\
        \mathbf{q}
    \end{pmatrix}
\end{equation}
is the phase-space vector for the spatial motion, with $\mathbf{p}$ and $\mathbf{q}$ denoting the canonical momenta and coordinates, respectively, $t$ is the asymptotically normalized coordinate time, and $\mathbf{h}_t$ specifies the corresponding phase-space flow.\\
Let $\mathbf{X}_0(t)$ be a solution of Eq.~\eqref{eq:eom}, and consider a
perturbation around this solution
\begin{equation*}
    \mathbf{X}(t)=\mathbf{X}_0(t)+\delta\mathbf{X}(t).
\end{equation*} 
Expanding $\mathbf{h}_t$ around $\mathbf{X}_0$ we obtain the dynamics of the perturbation
\begin{equation}
    \frac{d}{dt}\delta\mathbf{X}
    =\mathbf{K}(t)\,\delta\mathbf{X},
    \qquad
    K^i{}_j(t)=
    \left.\frac{\partial h_t^i}{\partial X^j}\right|_{\mathbf{X}_0(t)}\,,
    \label{eq:perturbation}
\end{equation}
where the matrix $\mathbf{K}$ is the stability matrix describing the local linearized flow along the reference orbit.

The evolution matrix ${\bf {L}}(t\,,t_0)$ describes the evolution of a perturbation from its initial value
\begin{equation}
    \label{eq:evolution-matrix-general-def}
    \delta\mathbf{X}(t)
    =\mathbf{L}(t\,,t_0)\,\delta\mathbf{X}(t_0)
    =\mathbf{L}(t\,,t_0)\,\delta\mathbf{X}_0\,.
\end{equation} 
Without loss of generality, the initial time is taken to be $t_0=0$ and we introduce the notation $\mathbf{L}(t\,,0)=\mathbf{L}(t)$. The evolution matrix satisfies 
\begin{equation}
    \frac{d{\bf L}}{dt}={\bf K}(t){\bf L}(t),
    \qquad {\bf L}(0)=\mathbb{I}\,,
    \label{eq:evolution}
\end{equation} together with  
the composition property
\begin{equation}
 {\bf L}(t_3,t_1)={\bf L}(t_3,t_2){\bf L}(t_2,t_1)\,.
 \label{eq:composition}
\end{equation}

The Lyapunov exponent is a property of the complete asymptotic evolution, and characterizes the asymptotic growth rate of an initial perturbation $\mathbf{\delta X}_0$ as 
\begin{equation}
    \lambda(\delta \mathbf{X}_0)
    =\lim_{t\to\infty}\frac{1}{t}
      \log\left(\frac{\lVert {\bf L}(t)\delta \mathbf{X}_0\rVert}
                        {\lVert\delta \mathbf{X}_0\rVert}\right).
    \label{eq:lyapunov-definition}
\end{equation}
whenever the limit exists. 

For circular orbits in stationary, spherically symmetric spacetimes, and equatorial circular orbits in stationary, axisymmetric spacetimes, an appropriate reduction of the radial perturbation equations yields a constant stability matrix $\mathbf K$, allowing Eq.~\eqref{eq:lyapunov-definition} to be evaluated directly, as in Ref.~\cite{Cardoso:2008bp}. For generic periodic noncircular orbits, $\mathbf K(t)$ varies along the trajectory. We therefore use Floquet theory to obtain the asymptotic growth rates from the linearized evolution over one period. This formulation applies to the periodic meridian null orbits of the MP spacetime  described in Sec.~\ref{subsec:Meridian-orbits}. 

For a periodic orbit with coordinate-time period $T$, the stability matrix is periodic, $\mathbf K(t+T)=\mathbf K(t)$. 
The evolution over one period defines the monodromy matrix, which we will also refer to as the Floquet matrix~\cite{Carpintero_2020}.

\begin{equation}
    {\bf F}={\bf L}(T)\,,
\end{equation} whose eigenvalues $\Lambda_j$ are the Floquet multipliers. A transverse multiplier with $|\Lambda_j|>1$ signals exponential instability. The unit multiplier associated with a displacement along the orbit describes a neutral direction and is excluded when assessing transverse stability. In Hamiltonian systems, by considering a Poincaré return map 
on a fixed-energy surface
, one can reduce the dimensionality 
of the problem without changing the non-trivial transverse
 Floquet multipliers.
The  Floquet multiplier with the largest modulus will be denoted by $\Lambda_+$. Unless otherwise specified, the matrices $\mathbf K$, $\mathbf L$ and $\mathbf F$ are defined with respect to the coordinate time $t$. 

Periodicity and Eq.~\eqref{eq:composition} imply~\cite{Carpintero_2020,Chaosbook}
\begin{equation}
    \mathbf{L}(nT\,,0) = \mathbf{F}^n\,,\qquad n\in\mathbb{N}\,.
\end{equation} Hence, after $n$ periods
\begin{equation*}
    \delta \mathbf{X}(nT)={\bf F}^n\delta \mathbf{X}_0\,.
\end{equation*} Using Eq.~\eqref{eq:lyapunov-definition} for the growing eigenvalue $\Lambda_+$ of $\mathbf{F}$, we can express the largest Lyapunov exponent as a function of the orbital period and the growing Floquet multiplyier~\footnote{This remains true without the need to impose the initial perturbation $\delta\mathbf{X}_0$ to be the eigenvector of $\mathbf{F}$ with eigenvalue $\Lambda_+$. Assuming that $\mathbf F$ has a complete set of eigenvectors $\mathbf v_j$, one can write $\delta\mathbf X_0=\sum_j c_j\mathbf v_j$. After $N$ periods, $\delta\mathbf X(NT)=\sum_j c_j\Lambda_j^N\mathbf v_j$. If $\Lambda_+$ is the unique multiplier of largest modulus and $c_+\neq0$, its contribution dominates asymptotically. Initial perturbations with $c_+=0$ instead grow at the largest rate among their nonzero Floquet components.  
}
\begin{equation}\label{eq:Lyapunov-periodic}
\begin{split}
    \lambda
    &=\lim_{t\to\infty}\frac{1}{t}\log|\Lambda_+^n|=\lim_{n\to\infty}\frac{1}{nT}\log|\Lambda_+^n|\\
    &=\frac{1}{T}\log|\Lambda_+|\,,
\end{split}
\end{equation} where we have used that the time for periodic orbits can be expressed as $t=nT$. 
 The Lyapunov exponent $\lambda$ is computed by taking the limit $t\to\infty$. For a periodic orbit, this limit is encoded by repeated applications of the Floquet matrix, because the infinite-time evolution consists of repeated periods. Hence, we can specify Eq.~\eqref{eq:lyapunov-definition} to the simple expression in Eq.~\eqref{eq:Lyapunov-periodic}. Floquet multipliers are invariant under smooth, invertible changes of phase-space coordinates around the orbit.~\footnote{Indeed, for $\widetilde{\mathbf X}=\mathbf g(\mathbf X)$
with Jacobian $\mathbf C_0$ at the initial point, periodicity implies
$\widetilde{\mathbf F}
    =\mathbf C_0\mathbf F\mathbf C_0^{-1}$,
 so the two monodromy matrices consequently have identical eigenvalues. 
 }
 The Lyapunov exponent additionally depends on the time parameter 
through the period $T$. Throughout this work, both $T$ and
$\lambda$ are defined using the asymptotically normalized
coordinate time.

The circular-orbit result in Ref.~\cite{Cardoso:2008bp} follows as a special case. If the stability matrix introduced above $\mathbf{K}$ was constant and of the form
\begin{equation}
    \mathbf{K} = \begin{pmatrix}
        0& K_1\\
        K_2 & 0
    \end{pmatrix}
\end{equation}
then Eq.~\eqref{eq:evolution} has the simple solution ${\bf L}(t)=e^{{\bf K}t}$ and the monodromy matrix takes the  form
\begin{equation}
    {\bf F}=e^{{\bf K}T}\,.
    \label{eq:Floquet}
\end{equation} For $K_1K_2>0$, the stability eigenvalues are $\pm\sqrt{K_1K_2}$ and the multipliers over one orbital period are
\begin{equation}
    \Lambda_\pm=e^{\pm T\sqrt{K_1K_2}}\,.
\end{equation}
Equation~\eqref{eq:Lyapunov-periodic} then gives
\begin{equation}
    \lambda_\pm=\pm\sqrt{K_1K_2}\,,
\end{equation}
recovering the known results for  circular orbits in stationary spherically symmetric spacetimes and equatorial circular orbits in stationary spacetimes~\cite{Cardoso:2008bp}. For generic periodic orbits, $\mathbf K(t)$ varies along the trajectory, and Eq.~\eqref{eq:evolution} determines the monodromy matrix.

\subsubsection{Numerical study of meridian orbits}
\label{subsec:numerical-results}
In the following, we apply the Floquet theory we introduced above to determine the period and orbital instability of the $S$-, $E$-, and $D$-orbits. We start with a numerical analysis that allows to solve for the location of these orbits and their properties exactly, without the need of approximations.  These orbits are  found by numerically  integrating the null geodesic equations~\eqref{eulerlagrho} and~\eqref{eulerlagz} using the initial condition in Eq.~\eqref{eq:Euler-Lagrange-initial-conditions}. 
The initial value $z_0$ for each orbit type is found through a bisection algorithm. 
 The algorithm select an initial interval $[z_0^{\min}, z_0^{\max}]$, whose boundary values correspond to two different dynamical outcomes: $z_0^{\min}$ yields a plunge into one of the two horizons, whereas $z_0^{\max}$ results in escape to infinity. At each step, the equations of motion are integrated from the midpoint 
\begin{equation*}
    z_0^{\mathrm{mid}} = \frac{z_0^{\min} + z_0^{\max}}{2}
\end{equation*}
and the interval is halved according to the resulting behavior of the orbit. The procedure is iterated until $z_0$ and the orbital parameters converge to the required accuracy, which is set so that the Floquet multiplier retains five significant digits. This results in a tolerance for the closing condition of the orbits of at least $10^{-3}$. Using this method, we recover the $S$-, $D$- and $E$-type periodic orbits previously identified in Ref.~\cite{Assumpcao:2018bka} which are shown in Figs.~\ref{fig:MPorbits_a_1}--\ref{fig:MPorbits_a_001_zoom}, and the evolution of the $D$ orbit for several values of $a/M$ in  Fig.~\ref{fig:Dorbits}.

For each type of unstable null periodic meridian orbit, we compute the period $T$, the growing Floquet multiplier $\Lambda_+$, and the Lyapunov exponent $\lambda$ numerically. The period is found by integrating Eq.~\eqref{eq:p-conserved:E}, while the calculation of $\Lambda_+$ and $\lambda$ follows from the Floquet theory described in Sec.~\ref{subsec:Floquet}. 
In particular, we  
express the autonomous system~\eqref{eq:eom} in 
terms of the affine parameter $\tau$ instead of the coordinate time $t$ 
and the components of the evolution matrix $\mathbf{h}_\tau(\mathbf{X})$ in Eq.~\eqref{eq:eom}
are obtained from the Hamilton's equations of motion
\begin{subequations}\label{eq:Hamilton-eqs}
    \begin{alignat}{2}
    \dot{p_i}&=-\frac{\partial \mathcal{H}^\text{MP}}{\partial q_i}\,,&\quad p&=(p_\rho,p_z)^T\\
    \dot{q_i}&=\frac{\partial \mathcal{H}^\text{MP}}{\partial p_i}\,,&\quad q&=(\rho,z)^T
\end{alignat}
\end{subequations}
with
\begin{equation}
    \mathcal{H}^\text{MP}=\frac{1}{2}\left(-U^2E^2+\frac{p_\rho^2+p_z^2}{U^2}\right)\,.
\end{equation}

The stability matrix for a periodic orbit $\gamma$ is explicitly given by
\begin{equation}
    {\bf K}_{\tau}(\tau)=\left.\begin{pmatrix}
        \displaystyle-\frac{\partial^2 \mathcal{H}^\text{MP}}{\partial q \partial p^T} & \displaystyle-\frac{\partial^2 \mathcal{H}^\text{MP}}{\partial q \partial q^T}\\\\
        \displaystyle\frac{\partial^2 \mathcal{H}^\text{MP}}{\partial p \partial p^T} & \displaystyle\frac{\partial^2 \mathcal{H}^\text{MP}}{\partial p \partial q^T}
    \end{pmatrix}  \right|_{(q,p)\,\in\,\gamma}\label{eq:stabilitymatrix-tau-MP}
\end{equation}
and can be used to obtain the associated Floquet matrix in Eq.~\eqref{eq:Floquet} 
by numerically integrating the differential equation~\eqref{eq:evolution} 
over one cycle.  
It can be shown that, even though the Floquet matrix ${\bf F}_\tau$ differs from the matrix ${\bf F}$ associated with the evolution 
in coordinate time $t$, the corresponding non-trivial transverse Floquet multipliers coincide because the Poincar\'e return map 
is invariant under this change in parametrization.
 Therefore, we extract the growing Floquet multiplier diagonalizing ${\bf F}_\tau$ and use it to compute the Lyapunov exponent by using Eq.~\eqref{eq:Lyapunov-periodic}. We denote by $\Lambda_S$, $\Lambda_D$ and $\Lambda_E$ the growing Floquet multipliers associated with the 
$S$-, $D$- and $E$-orbits, respectively.

Table~\ref{tab:OrbParams} shows the values of $z_0$ and the orbital parameters computed for several values of $a/M$ for all three types of orbits. Table~\ref{tab:OrbParamsD-small-sep} lists the same parameters for the $D$-orbit at additional values of $a/M$ with $a/M < 1$.

\begin{table}
\centering
    \begin{subtable}{0.5\textwidth}
        \centering
        \begin{tabular}{c|c|c|c|c|c}\hline\hline
       &$a/M$  & $z_0/M$ & $T_S/M$ & $\Lambda_S$ & $M\lambda_S$\\\hline
       &0.01  & 0.123 & 1292.486 & 173.73 & 0.003990\\
       &0.05  & 0.288 & 281.968 & 171.30 & 0.01824\\
       $S$&0.1  & 0.422 & 154.428 & 162.74 & 0.03297\\
       &0.5  & 1.093 & 50.991 & 119.45 & 0.09380\\
       &1  & 1.720 & 37.926 & 99.124 & 0.1212\\\hline
    \end{tabular}
    \label{tab:TypeSparams}
    \end{subtable}\\
    
    \vspace*{0.3cm}
    \begin{subtable}{0.5\textwidth}
        \centering
        \begin{tabular}{c|c|c|c|c|c}\hline\hline
       &$a/M$  & $z_0/M$ & $T_D/M$ & $\Lambda_D$  & $M\lambda_D$\\\hline
       &0.01  & 2.00008 & 50.266 & 85.034 & 0.08839\\
       &0.05  & 2.0021 & 50.273 & 85.374 & 0.08846\\
       $D$&0.1  & 2.0083 & 50.297 & 86.434 & 0.08866\\
       &0.5  & 2.185 & 50.991 & 119.45 & 0.09380\\
       &1  & 2.591 & 52.728 & 215.72 & 0.1019\\\hline
    \end{tabular}
    \label{tab:TypeDparams}
    \end{subtable}\\
    
    \vspace*{0.3cm}
    \begin{subtable}{0.5\textwidth}
        \centering
        \begin{tabular}{c|c|c|c|c|c}\hline\hline
       &$a/M$  & $z_0/M$ & $T_E/M$& $\Lambda_E$ & $M\lambda_E$\\\hline
       &0.01  & 0.126 & 2585.421 & 32043 & 0.004013\\
       &0.05  & 0.296 & 564.528 & 31851 & 0.01837\\
      $E$ &0.1  & 0.436 & 309.600 & 30291 & 0.03333\\
       &0.5  & 1.148 & 104.024 & 21204& 0.09576\\
       &1  & 1.828 & 79.877 & 16996 & 0.1219\\\hline
    \end{tabular}
    \label{tab:TypeEparams}
    \end{subtable}
    \caption{Orbital period, initial coordinate value $z_0$ (See Eq.~\eqref{eq:Euler-Lagrange-initial-conditions})
    , Lyapunov exponent, and Floquet multiplier for the $S$, $D$, and $E$-orbits as a function of the black hole separation $a/M$. 
    } 
     \label{tab:OrbParams}
\end{table}
\begin{table}[h!]
        \centering
        \begin{tabular}{c|c|c|c|c}\hline\hline
       $a/M$  & $z_0/M$ & $T_D/M$ & $\Lambda_D$ & $M\lambda_D$\\\hline
0.001 & 2.00000083 & 50.265 & 85.020& 0.08838838\\
0.002 & 2.0000033 & 50.265 & 85.020& 0.0883884\\
0.004 & 2.000013 & 50.266 & 85.022& 0.0883888\\
0.006 & 2.000030 & 50.266& 85.025 & 0.0883893\\
0.008 & 2.000053& 50.266& 85.029 & 0.088390\\
0.02 & 2.00033 & 50.267 & 85.076& 0.08840\\
0.04 & 2.0013 & 50.270& 85.246& 0.08843\\
0.06 & 2.0030& 50.277 & 85.529 & 0.08849\\
0.08 & 2.0053 & 50.286 & 85.925 & 0.08856\\
0.2 & 2.033 & 50.389 & 90.656& 0.08944\\
0.4 & 2.123& 50.742 & 107.257 & 0.09214\\
0.6 & 2.256 & 51.280 & 134.116 & 0.09553\\
0.8 & 2.415& 51.955 & 170.484 & 0.09890\\\hline
\end{tabular}

    \caption{Orbital parameters for the $D$-orbit in the small separation regime.
    }
    \label{tab:OrbParamsD-small-sep}
\end{table}

In the limit of small separations ($a/M\leq 0.1$), the parameters of the $D$-orbit approach those of the light ring of an extremal Reissner-Nordstr\"om black hole of mass $2M$, which for reference are given by 
\begin{align*}
T_\text{LR}^{(\text{RN})}&=16\pi M \simeq 50.265\, M\,,\\
\lambda_\text{LR}^{(\text{RN})} &= \frac{1}{8\sqrt{2}M}\simeq 0.08839/M\,.
\end{align*}

In the small separation limit, the $E$ orbit approaches the two $S$-orbits, as seen in Fig.~\ref{fig:MPorbits_a_001_zoom}. As a result, the period of the $E$-orbit is roughly double that of the $S$-orbit. Similarly, the growing Floquet multipliers are approximately squared, and the Lyapunov exponents remain nearly unchanged.   From the $z_0$ values listed in Tab.~\ref{tab:OrbParams}, it is manifest that 
  the $S$- and $E$- orbits lie in a region where the $r$ coordinate spans from $r\sim 0$ (with $r=0$ for the $E$-orbit) to $r\sim \sqrt{aM}$ (see also Fig.~\ref{fig:MPorbits_a_001_zoom}). Hence, in the small separation limit, the $S$ and $E$-orbits are  well separated from the $D$-orbit, located around  $r\simeq2M$ (see Fig.~\ref{fig:Dorbits}). 
We reserve to future work a detailed analysis of the regime of large separation.  

In the following sections, we focus on the $D$-orbit in the  small separation limit, where its properties can be investigated analytically through a perturbative expansion and compared with the numerical results in Tab.~\ref{tab:OrbParamsD-small-sep}.



\subsection{The Birkhoff Normal Form method}
\label{subsec:BNF}
The Birkhoff Normal Form (BNF) method~\cite{Gustavson1966,birkhoff1927dynamical} simplifies the Hamiltonian dynamics near a reference orbit through a sequence of canonical transformations. Combined with semiclassical quantization, this construction provides a framework for computing resonance expansions associated with unstable periodic orbits.  
The familiar WKB method, used extensively in black hole perturbation theory~\cite{IyerWill1, IyerWill2}, applies to one-dimensional wave equations obtained after using separation of variables, as summarized in the discussion around Eq.~\eqref{eq:wave-equation-Sch}. For the MP spacetime, the dynamics is generally non-integrable~\cite{Yurtsever:1995}, and a comparable reduction to a separable radial wave equation is not possible. 
 The BNF method instead organizes the dynamics locally around a chosen periodic orbit, without requiring global integrability. 
We use this construction, following the exposition in Ref.~\cite{BEckhardt_1986}, to study the eikonal resonances associated with the deformed periodic orbits discussed in Sec.~\ref{subsec:Meridian-orbits}.~\footnote{
While the BNF method allows us to derive the eikonal resonances from the Hamiltonian dynamics in the neighborhood of a periodic null orbit, it is also interesting to investigate how these resonances emerge from the propagation of wave perturbations in the binary spacetime. To this end, in Sec.~\ref{sec:QNMs} we complement the BNF analysis with a WKB calculation based on a perturbative treatment of the wave equation for a neutral, massless scalar field in the small-separation regime. 
}

 In the following, we briefly describe the BNF method near a hyperbolic null periodic orbit $\gamma$ of a Hamiltonian system with two degrees of freedom. We assume that $\gamma$ belongs locally to a smooth family of periodic orbits, parametrized by the action $J$, and that its transverse Poincar\'e return map is hyperbolic, with positive Floquet multipliers $\Lambda_\pm = e^{\pm \lambda T}$ and $\lambda>0$ as introduced in Sec.~\ref{subsec:Floquet}. These assumptions allow us to introduce canonical coordinates $(x\,,p_x\,,\vartheta\,,J)$  adapted to the orbit $\gamma$, with   a transverse pair $(x\,,p_x)$ and a longitudinal action-angle pair $(\vartheta\,,J)$. The angle $\vartheta$ is 2$\pi$-periodic and parametrizes the position along the orbit, while  $J$ is its conjugate action variable. The pair $(x,p_x)$ describes transverse deviations from $\gamma$. In terms of these variables, the orbit $\gamma$ is located at $J=J_0$ and $x=p_x=0$. The orbit is then stationary in its transverse variables and $\vartheta$ evolves along it. This is the starting point for the BNF method.

 To maintain the time convention adopted in Sec.~\ref{subsec:Floquet}, we work with the reduced spatial Hamiltonian generating evolution in coordinate time $t$. For meridian null geodesics in the MP spacetime, this Hamiltonian is 
 \begin{equation}
     \mathcal{H}_t = -p_t
 \end{equation} and its conserved value is denoted by $E$. 
Below, $H_{\text{eff}}$ denotes this Hamiltonian expressed in canonical coordinates and Taylor expanded in the transverse direction around the reference orbit $\gamma$
\begin{equation}\label{eq:eff-H}
    H_{\mathrm{eff}}= H_0(J)+H_2(x,p_x,\vartheta;J)
+H_3(x\,,p_x\,,\vartheta\,;J)+\cdots 
\end{equation}
where $H_k$ is homogeneous of degree $k$ in $(x\,,p_x)$. 
The absence of a linear transverse term $H_1$ follows from the invariance of the reference family $x=p_x=0$.

This expanded Hamiltonian is in general not in normal form, i.e., the terms $H_k$, for $k\geq2$ are not independent of the oscillatory phase space variable $\vartheta$ and the transverse dependence is not uniquely through a hyperbolic invariant. A canonical Floquet transformation reduces the quadratic transverse Hamiltonian to a form independent of $\vartheta$. Using suitable transverse canonical coordinates $(X\,,P_X) $, we obtain
\begin{equation}
    H_{\text{eff}}  = H_0(J) + \lambda(J) I+\sum_{k\geq3}H_k (X\,,P_X\,,\vartheta\,;J)\,,
\end{equation} where $I$ is in normal form
\begin{equation}
    I=\frac{1}{2}\left(P_X^2-X^2\right)\,.
\end{equation}
The new canonical variables satisfy the linearized equations
\begin{equation}
    \frac{\d X}{\d t} = \lambda(J_0) P_X\,, \quad \frac{\d P_X}{\d t} = \lambda(J_0) X\,,
\end{equation} and have exponentially growing and decaying solutions with rates $\pm\lambda$ along $t$. Hence, the quadratic coefficient is precisely the coordinate-time Lyapunov exponent $\lambda(J_0)=\log|\Lambda_+|/T$ defined in Sec.~\ref{subsec:Floquet}. Along the reference orbit, 
\begin{equation}
    \frac{\d\vartheta}{\d t} = H_0^\prime (J_0) =\frac{2\pi}{T}\,.
\end{equation}

The higher-order normalization proceeds through successive near-identity canonical transformations.~\footnote{See Ref.~\cite{vandeMeent:2017zgy} for an application of near-identity transformations for binary systems in the extreme mass-ratio limit. } At each step, a generating function $S(q\,,p)$ defines 
\begin{equation}
    Q_a = q_a+\eta \frac{\partial S}{\partial p_a} + \mathrm{O}(\eta^2)\,,\quad P_a = p_a-\eta \frac{\partial S}{\partial q_a} + \mathrm{O}(\eta^2)\,,
 \end{equation} where $q=(X\,,\vartheta)$, $p = (P_X\,,J)$, and $\eta$ is a bookkeeping parameter.  Expressed in the new variables, the Hamiltonian becomes 
 \begin{equation}
     H_{\text{eff}}^\prime = H_{\text{eff}} + \eta \{ H_{\text{eff}}\,,S\} + \mathrm{O}(\eta^2)\,,
 \end{equation} where $\{\quad\}$ denotes the Poisson bracket.~\footnote{Explicitly, the Poisson bracket is given by $\{A\,,B\} =  \partial_X A\, \partial_{P_X} B-\partial_{P_X}A\,\partial_X B+\partial_\vartheta A\, \partial_J B-\partial_JA\,\partial_\vartheta B$.} 
 The transformation preserves the Hamiltonian while changing its coordinate representation. At order $k$, the generator $S_k$ is chosen to solve the equation~\cite{BEckhardt_1986}
 \begin{equation}
     \{H_0(J)+\lambda(J)I\,,S_k\} = Z_k-H_k\,,
 \end{equation}
 where $H_k$ includes the contributions arising from the previous normalization steps and $Z_k$ retains the resonant terms that cannot be eliminated by this transformation. For a hyperbolic periodic orbit, these terms are independent of $\vartheta$ and depend on the transverse variables only through the invariant $I$. Iterating this procedure up to a chosen transverse order $N$, we obtain
  \begin{equation}
     H_{\text{eff}}^{\prime\prime} =H_0(J)+\lambda(J) I+\sum_{j=2}^{N/2} a_j(J)I^j+\mathcal{R}_{N+1}\,, 
 \end{equation} where $\mathcal{R}_{N+1}=\mathrm{O(\lVert X\,,P_X\rVert^{N+1})}$ contains all of the terms beyond transverse order $N$, and $a_j$ are coefficients in the expansion. The effective Hamiltonian to order $N$ is expressed in normal form, which is independent of $\vartheta$, and hence $J$ and $I$ are conserved to this order. 
  
  To obtain semiclassical resonances, we impose longitudinal phase quantization and outgoing conditions in the unstable transverse direction. With the action normalization
  \begin{equation}
      J=\frac{1}{2\pi} \oint p_a \d q^a\,,
  \end{equation} the leading quantization  conditions read~\cite{Waalkens_2007}
\begin{equation}\label{eq:quantization-cond}
 J_k=\hbar\left(k+\frac{\mu}{4}\right)\,,\quad I_n=-i\hbar\left(n+\frac12\right)\,, 
\end{equation}
where $\hbar$ denotes the semiclassical expansion parameter,  $k$ is the longitudinal quantum number, $\mu$ is the Maslov index,~\footnote{
For the Reissner-Nordstr\"om photon orbit, the Maslov index is equal to 2. This is still true also for small deformation of the $D$-orbit and it is determined by the fact that if one considers the family of null trajectories generated by axial rotations of the $D$-orbit, they intersect the symmetry axis 2 times, at $\theta=0$ and $\theta=\pi$, where they develop caustics with the same structure as for the Reissner-Nordstr\"om photon orbit. Therefore also in the case under study here, we have $\mu=2$.}
  and $n$ is the transverse overtone number. The sign in the quantization of $I$ selects decaying resonances with the time convention $e^{-i\omega t}$.~\footnote{The  minus sign in the quantization rule for $I$ follows from that of a 1D harmonic oscillator with angular frequency $-i$.} 
The  quantization conditions in Eq.~\eqref{eq:quantization-cond} are inserted in the normal form to obtain the semiclassical resonance expansion. Its principal contribution is determined by the classical function $H_{\text{eff}}^{\prime\prime}(J_k\,,I_n)$, while higher-order terms can require additional quantum corrections, explicitly giving  
\begin{equation}
    \mathcal{E}_{kn} = H_0(J_k)-i\hbar \lambda(J_k) \left(n+\frac{1}{2}\right)+\cdots
\end{equation} Since the Hamiltonian generates coordinate-time evolution, the spectral value $\mathcal{E}_{kn}$ is related to the frequency by $\mathcal{E}_{kn}=\hbar \omega_{kn}$. 
\section{Eikonal resonances for the meridian $D$-orbit in the small separation limit}
\label{sec:smallsep}
To assess the consistency of our numerical results, we analyze the small separation limit of the MP binary focusing on the $D$-orbit, for which we can obtain analytic expressions for the orbital parameters and the eikonal resonances following the methods described in Sec.~\ref{sec:Math}. In this section, we work in the limit 
\begin{equation}
    \epsilon\ll1\,,
\end{equation} where $\epsilon$ was introduced in Eq.~\eqref{eq:epsilon-def}. Expanding the potential~\eqref{eq:U:outer} to leading order in $\epsilon$, we obtain
\begin{equation}\label{eq:U-perturbative}
    U=U_0+\epsilon U_1 +\mathrm{O}(\epsilon^2)\,,\quad U_1 = 2\left(\frac{M}{r}\right)^3 P_2(\cos\theta)\,,
\end{equation}  where $U_0$ is the extremal Reissner--Nordstr\"om potential in Eq.~\eqref{eq:U-RN}.
In the following, we derive the location and period of the $D$-orbit in Sec.~\ref{sec:D-orbit in small eps}, its dynamical instability in Sec.~\ref{sec:dyn-instability-typeD-small eps}, and  the eikonal resonances associated with the $D$-orbit in the small separation limit in Sec.~\ref{sec:Eikonal-resonance-type D-small eps}. 
In our perturbative analysis, we retain terms up to linear order in \(\epsilon\), corresponding to quadratic order in the black-hole separation.

\subsection{The meridian $D$-orbit }
\label{sec:D-orbit in small eps}
In the $\epsilon\to0$ limit, the MP geometry reduces to that of a single extremal Reissner--Nordstr\"om black hole of mass $2M$. Correspondingly, the $D$-orbit approaches its circular photon orbit, which lies at $r_D = 2M$. For finite separation $\epsilon\neq0$ the MP spacetime contains two disconnected black holes, and the $D$-orbit is no longer circular as the gravitational field acquires higher order multipole corrections. To linear order in $\epsilon$, we parametrize this deformation as 
\begin{equation} \label{eq:r-Dorbit}
    r_D= 2M+\epsilon M f(\theta)+\mathrm{O}(\epsilon^2)\,,
\end{equation} where $f(\theta)$ is a dimensionless angular function describing the angular dependence of the orbit. For a null geodesic, the line element vanishes
\begin{equation}
    \d s^2 = -U^{-2} \d t^2 +U^2 (\d r^2 +r^2 \d \Omega^2) = 0
\end{equation} from which we obtain the coordinate travel time along a null geodesic restricted to the meridian plane
\begin{equation}\label{eq:T}
    T= \oint_\gamma \d t = \int_0^{2\pi} F[r\,,r^\prime\,,\theta] \d\theta\,, 
\end{equation} with $F[r\,,r^\prime\,,\theta] =  U^2 \sqrt{(r^\prime)^2 + r^2}$ and the prime denoting derivative with respect to $\theta$. Since the MP spacetime is static, we can use Fermat's principle to determine the trajectory of the $D$-orbit. Fermat's principle states that the coordinate travel time along a null geodesic is stationary under variations of its spatial trajectory. From the null condition above, we can identify the 
 $D$-orbit as a closed stationary curve of the coordinate travel-time functional 
\begin{equation}
    \delta T  = \int_0^{2\pi} \delta F \d\theta  =0\,, 
\end{equation} which yields the Euler-Lagrange equation
\begin{equation}
    \frac{\partial F}{\partial r} -\frac{\d}{\d\theta} \left(\frac{\partial F}{\partial r^\prime}\right)=0\,,
\end{equation} with $F$ expanded to  order $\epsilon$ around the $D$-orbit. The computation is straightforward, and imposing periodic boundary conditions on the variations of the closed orbit, we obtain
\begin{equation}
    -4f^{\prime\prime} +2f +4U_1(2M\,,\theta) +16M \partial_r U_1(2M\,,\theta) = 0\,.
\end{equation} Using Eq.~\eqref{eq:U-perturbative}, we need to solve
\begin{equation}
    f^{\prime\prime} -\frac{1}{2} f +\frac{5}{4} P_2(\cos\theta)=0\,, 
\end{equation} which has the periodic solution
\begin{equation}\label{eq:f}
  f(\theta) =  \frac{5}{24} (3+\cos 2\theta)\,.
\end{equation}
Now that we have found the $D$-orbit  
in the MP spacetime to leading order in $\epsilon$, we can compute the period of the photons traveling on the $D$-orbit by using Eq.~\eqref{eq:T} together with Eq.~\eqref{eq:f}
\begin{equation}\label{eq:TD-Fermat}
\begin{split}
    T_D &= \int_0^{2\pi} F[2M+\epsilon M f(\theta), \epsilon M f^\prime(\theta),\theta] \d\theta\\
    &= 16\pi M \left(1+\frac{\epsilon}{16}\right) + \mathrm{O}(\epsilon^2)\,,
\end{split}
\end{equation} and the mean angular frequency as 
\begin{equation}\label{eq:OmegaD}
    \Omega_D= \frac{2\pi}{T_D} = \frac{1}{8M} \left(1-\frac{\epsilon}{16}\right)+\mathrm{O}(\epsilon^2)\,.
\end{equation} 
%



\subsection{Dynamical instability of the meridian $D$-orbit }
\label{sec:dyn-instability-typeD-small eps}
 We now turn to the analysis of the dynamical stability of the type $D$-orbit. To this end, we consider the evolution of infinitesimal perturbations about the reference null geodesic, which we take to be the $D$-orbit, governed by the geodesic deviation equation. Consider a congruence of null geodesics characterized by the parameter $b$ and parametrized by an affine parameter $\tau$ 
  such that $x^\mu(\tau\,,b=0)=x^\mu_D(\tau)$. Expanding around the $D$-orbit $x^\mu_D$ to linear order, we obtain
\begin{equation}
    \hat{x}^\mu(\tau) = x_D^\mu (\tau) + b V^\mu(\tau)+\mathrm{O}(b^2)
\end{equation} where 
\begin{equation}
    V^\mu (\tau) = \frac{\partial x^\mu}{\partial b}\Bigg|_{b=0}\,.
\end{equation} The geodesic deviation equation  is 
\begin{equation}
    \frac{D^2 }{\d\tau^2} V^\mu = -R^\mu_{\nu\rho\sigma} V^{\rho} \frac{\d x^\nu}{\d\tau}\frac{\d x^\sigma}{\d\tau}\,.
\end{equation} For the $D$-orbit, we have set $\phi =0$, and consider motion restricted to the meridian plane 
\begin{equation}
    x^\mu = (t\,,r\,,\theta\,,0)\,, \quad V^\mu = (V^t\,,V^r\,,V^\theta\,,0)\,.
\end{equation} Expanding the geodesic equation around $\hat{x}^\mu = x_D^\mu+b V^\mu$ and using the 4-momentum $p^\mu$,
\begin{equation}\label{eq:4-momentum}
    p^\mu = \left(E U^2\,, \frac{E \frac{\d r_D}{\d\theta}}{\sqrt{r_D^2 + \left(r_D^\prime\right)^2}}\,,\frac{E}{\sqrt{r_D^2 + \left(r_D^\prime\right)^2}}\,,0\right)\,,
\end{equation} where the components of the 4-momentum are evaluated along the $D$-orbit, the orbital energy $E$ was introduced in Eq.~\eqref{eq:p-conserved:E}, and the prime denotes differentiation with respect to $\theta$. We obtain a system of three linear second-order differential equations for the non-trivial components of $V^\mu$
\begin{equation}\label{eq:geodesic-dev-eq}
    \frac{\d^2V^\mu}{\d\tau^2} +2\Gamma^\mu_{\nu\rho} p^\nu \frac{\d V^\rho}{\d\tau} +V^\rho \partial_\rho \Gamma_{\nu\sigma}^\mu p^\nu p^\sigma = 0\,.
\end{equation} 

Since the $D$-orbit is periodic and we wish to study the instability of the orbit after one period, it is convenient to reparametrize the geodesic deviation equation in terms of $\theta$. Using the chain rule and defining the matrices
\begin{subequations}
\begin{align}\label{eq:A-B-matrix}
    A_\rho^\mu &\equiv \frac{1}{\dot{\theta}^2}\left[\frac{\d}{\d\tau}\left(\frac{\d\theta}{\d\tau}\right)\delta^\mu_\rho + 2\dot{\theta} \Gamma_{\nu\rho}^\mu p^\nu\right]\,,\\ B_\rho^\mu &\equiv\frac{1}{\dot{\theta}^2} \partial_\rho \Gamma_{\nu\sigma}^\mu p^\nu p^\sigma\,, 
\end{align}
\end{subequations}
allows to rewrite Eq.~\eqref{eq:geodesic-dev-eq} in matrix form as
\begin{equation}\label{eq:geodesic-dev-eq-matrix}
    \frac{\d^2\mathbf{V}}{\d\theta^2} +\mathbf{A} \frac{\d \mathbf{V}}{\d\theta} + \mathbf{B} \mathbf{V} = 0\,.
\end{equation} Furthermore, any second-order linear differential equation can be rewritten as a linear first-order differential equation by introducing~\cite{wasow1965asymptotic} 
\begin{equation}
    \mathbf{Y}=\left(\begin{matrix}
        \mathbf{V}\\
        \frac{\d\mathbf{V}}{\d\theta}
    \end{matrix}\right)\,.
\end{equation} In terms of $\mathbf{Y}$, Eq.~\eqref{eq:geodesic-dev-eq-matrix} is simply
\begin{equation}\label{eq:1st-order-geo-dev-eq}
    \frac{\d \mathbf{Y}}{\d\theta} = \mathbf{K}(\theta) \mathbf{Y}\,,
\end{equation} 
where  $\mathbf{K}$ is the stability matrix defined analogously as in Eq.~\eqref{eq:perturbation} and parametrized in terms of $\theta$, that takes the explicit form 
\begin{equation}\label{eq:M-matrix}
    \mathbf{K} = \left(\begin{matrix}
        \mathbf{0} & \mathbf{I}\\
        -\mathbf{B} & -\mathbf{A}
    \end{matrix}\right)\,.
\end{equation} $\mathbf{K}$ is a $6\times6$ matrix governing the linearized evolution of the deviation vector, and the square matrices $\textbf{A}\,,\textbf{B}\,,$ and $\textbf{I}$ are $3\times3$ matrices. 

The corresponding evolution matrix $\mathbf{L}(\theta\,,\theta_0)$ in Eq.~\eqref{eq:evolution-matrix-general-def}  is parametrized in terms of the angle rather than the coordinate time,  
and it follows from solving the matricial differential equation in Eq.~\eqref{eq:evolution}. Explicitly,   
\begin{equation}\label{eq:evol-equation}
    \frac{\d}{\d\theta}\mathbf{L}(\theta\,,\theta_0) = \mathbf{K}(\theta) \mathbf{L}(\theta\,,\theta_0)\,.
\end{equation}
As discussed in Sec.~\ref{subsec:Floquet}, the Floquet matrix is the evolution matrix after one orbital period given in Eq.~\eqref{eq:Floquet}, which in terms of $\theta$ is just  
\begin{equation}\label{eq:Floquet-matrix-D-small}
    \mathbf{F} = \mathbf{L}(\theta_0+2\pi,\theta_0)\,,
\end{equation} and the Floquet multipliers, its eigenvalues. Without loss of generality we can set $\theta_0 = 0$ and the period $T_\theta = 2\pi$.  
Eq.~\eqref{eq:evol-equation} can be solved perturbatively. Expanding the evolution and stability matrices around $\epsilon=0$ to leading order in $\epsilon$, and using the initial conditions $\mathbf{L}_0(0) = \mathbf{I}$ and $\mathbf{L}_1(0) = \mathbf{0}$, we obtain the 
following linear matrix differential equations
\begin{subequations}\label{eq:L-eq-pert}
\begin{align}\label{eq:L-eq-pert:0}
\mathrm{O}(\epsilon^0): & \quad\frac{\d\mathbf{L}_0}{\d\theta} = \mathbf{K}_0 \mathbf{L}_0\,,\\ \label{eq:L-eq-pert:1}
\mathrm{O}(\epsilon): & \quad \frac{\d\mathbf{L}_1}{\d\theta} = \mathbf{K}_1 \mathbf{L}_0+\mathbf{K}_0 \mathbf{L}_1\,.
\end{align} 
\end{subequations}
The matrix  $\mathbf{K}_0$ is constant and given by 
\begin{equation}
    \mathrm{K}_0 = \left(\begin{matrix}
        \mathrm{0} & \mathrm{I}\\
        -\mathbf{B}_0 & -\mathbf{A}_0
    \end{matrix}\right)
\end{equation} with 
\begin{equation}
    \mathbf{A}_0 = \left(\begin{matrix}
        0&4&0\\
        1/4& 0& -2 M \\
        0& \frac{1}{2 M}& 0 
    \end{matrix}\right)\,,\quad \mathbf{B}_0 = \left(\begin{matrix}
        0 & 0& 0\\
        0& -\frac{1}{2}&  0\\
        0& 0& 0
    \end{matrix}\right)\,.
\end{equation}
The linear order correction to the $\mathbf{K}$ matrix, obtained by expanding Eq.~\eqref{eq:M-matrix} around the $D$-orbit to order $\epsilon$ is
\begin{equation}\label{eq:M1}
    \mathbf{K}_1(\theta)=\left(\begin{matrix}
        0& 0 \\
        -\mathbf{\mathcal{B}}_1 -f \mathbf{\mathcal{B}}_0 & -\mathbf{\mathcal{A}}_1-\frac{f}{2} \mathbf{\mathcal{A}}_0 +\frac{f^\prime}{2} \mathbf{I}
    \end{matrix}\right)
\end{equation} with $\mathbf{\mathcal{A}}_{0\,,1}$ and $\mathbf{\mathcal{B}}_{0\,,1}$ the expansions of 
\begin{equation}
    \mathcal{A}_\rho^\mu = \frac{4M}{E} \Gamma_{\nu\rho}^\mu p^\nu\,,\quad \mathcal{B}_\rho^\mu = \frac{4M^2}{E^2} \partial_\rho \Gamma_{\nu\sigma}^\mu p^\nu p^\sigma
\end{equation}
to zeroth and linear order in $\epsilon$, and the factors of $f$ arising from the correction to the variation of $\theta$ with respect to the affine parameter $\tau$, $\dot \theta_D = \frac{E}{2M} \left(1-\frac{\epsilon}{2} f(\theta)\right)+\mathrm{O}(\epsilon^2)$.

Since $\mathbf{K}_0$ is a constant matrix, Eq.~\eqref{eq:L-eq-pert:0} is trivial to solve and yields
\begin{equation}
    \mathbf{L}_0(\theta) = \exp\left(\mathbf{K}_0 \theta\right)\,.
\end{equation} 
 Hence, Eq.~\eqref{eq:L-eq-pert:1} has the solution
\begin{equation}
    \mathbf{L}_1(\theta) = \int_0^{\theta}\exp(\mathbf{K}_0(\theta-\theta^\prime)) \mathbf{K}_1(\theta^\prime) \exp(\mathbf{K}_0\theta^\prime)\d\theta^\prime\,. 
\end{equation}
The Floquet matrix is simply
\begin{equation}
\begin{split}
     \mathbf{F} &= \mathbf{L}(2\pi) = \exp\left(2\pi\mathbf{K}_0 \right) \\
     &+ \epsilon \int_0^{2\pi}\exp((2\pi-\theta^\prime)\mathbf{K}_0) \mathbf{K}_1(\theta^\prime) \exp(\mathbf{K}_0\theta^\prime)\d\theta^\prime\,,
\end{split}
\end{equation} which is naturally split as $\mathbf{F} = \mathbf{F}_0+\epsilon\mathbf{F}_1$. The Floquet multipliers are the eigenvalues of the matrix $\mathbf{F}$, which satisfy
\begin{equation}
    \mathbf{F}.\mathbf{v} = \Lambda \mathbf{v}
\end{equation} where $\Lambda$ denote the eigenvalues of $\mathbf{F}$, and $\mathbf{v}$ its eigenvectors. Expanding the eigenvalues and eigenvectors up to linear order in $\epsilon$ 
 we obtain the linearized eigenvalue equation to leading and first order in $\epsilon$
\begin{subequations}\label{eq:eigenvalues}
    \begin{align}\label{eq:eigenvalues:0}
        \mathrm{O}(\epsilon^0):& \quad \mathbf{F}_0 \mathbf{v}_0 = \Lambda_0 \mathbf{v}_0\\\label{eq:eigenvalues:1}
        \mathrm{O}(\epsilon):& \quad (\mathbf{F}_1-\Lambda_1 \mathbf{I})\mathbf{v}_0 + (\mathbf{F}_0-\Lambda_0\mathbf{I})\mathbf{v}_1 = 0 
    \end{align}
\end{subequations}The first equation can be readily solved and yields the largest eigenvalue 
\begin{equation}
    \Lambda_{+,0} = e^{\sqrt{2}\pi}\,. 
\end{equation} To solve the $\mathrm{O}(\epsilon)$ equation we multiply it by the left eigenvector $\mathbf{w}_0$, which satisfies $\mathbf{w}_0^T \mathbf{F}_0 = \Lambda_0 \mathbf{w}_0$
. The right and left eigenvectors are explicitly 
\begin{subequations}
    \begin{align}\label{eq:eigenvectors}
        \textbf{v}_{+,0} &= (8 \sqrt{2} M\,, -2 M\,, \sqrt{2}\,, 8 M\,, -\sqrt{2} M\,, 1)^T\,, \\
        \mathbf{w}_{+,0} &= \left(0\,, \frac{1}{4 M}\,, 0\,, -\frac{1}{8 M}\,, \frac{1}{2 \sqrt{2} M}\,, 1\right)^T\,.
    \end{align}
\end{subequations}
Through this operation, the second term in Eq.~\eqref{eq:eigenvalues:1} vanishes. Hence, we can solve the scalar equation for the eigenvalue $\Lambda_1$, and obtain
\begin{equation}
    \Lambda_1 = \frac{\mathbf{w}_0^T\mathbf{F}_1 \mathbf{v}_0}{\mathbf{w}_0^T \mathbf{v}_0}\,.
\end{equation} To obtain the Lyapunov exponent we are interested on the largest eigenvalue, and its corresponding eigenvector, which we denote with the subscript $+$. 

The product $(\mathbf{w}_{+,0})^T.\mathbf{v}_{{+,0}}=-1$, and since both $\mathbf{v}_{+,0}$ and $\mathbf{w}_{+,0}$ are constant vectors, we can introduce the product in the integral in $\mathbf{F}_1$, which yields
\begin{equation}\label{eq:lambda1pl}
\begin{split}
    \Lambda_{+,1} &= -\int_0^{2\pi}(\mathbf{w}_{+,0})^T e^{((2\pi-\theta^\prime)\mathbf{K}_0)}  \mathbf{K}_1(\theta^\prime) e^{\mathbf{K}_0\theta^\prime}\mathbf{v}_{+,0}\d\theta^\prime\\
    &= -\int_0^{2\pi} e^{\sqrt{2}\pi} (\mathbf{w}_{+,0})^T\mathbf{K}_1(\theta^\prime) \mathbf{v}_{+,0} \d\theta^\prime\,,
\end{split} 
\end{equation}
where the second equality follows from the fact that $\mathbf{w}_{+,0}$ and $\mathbf{v}_{+,0}$ are left and right eigenvectors of $\mathbf{K}_0$. 
The matrix $\mathbf{K}_1$, given in Eq.~\eqref{eq:M1}, 
depends explicitly  on $\theta$. However, after some algebra, $\mathbf{K}_1$ can be conveniently written as 
\begin{equation}
    \mathbf{K}_1(\theta) = \mathbf{K}_1^{(a)} +\sin 2\theta \mathbf{K}_1^{(b)} + \cos 2\theta \mathbf{K}_1^{(c)} 
\end{equation} where $\mathbf{K}_1^{(a,b,c)}$ are constant matrices. 

\begin{figure}
\centering
\includegraphics[width=0.915\linewidth]{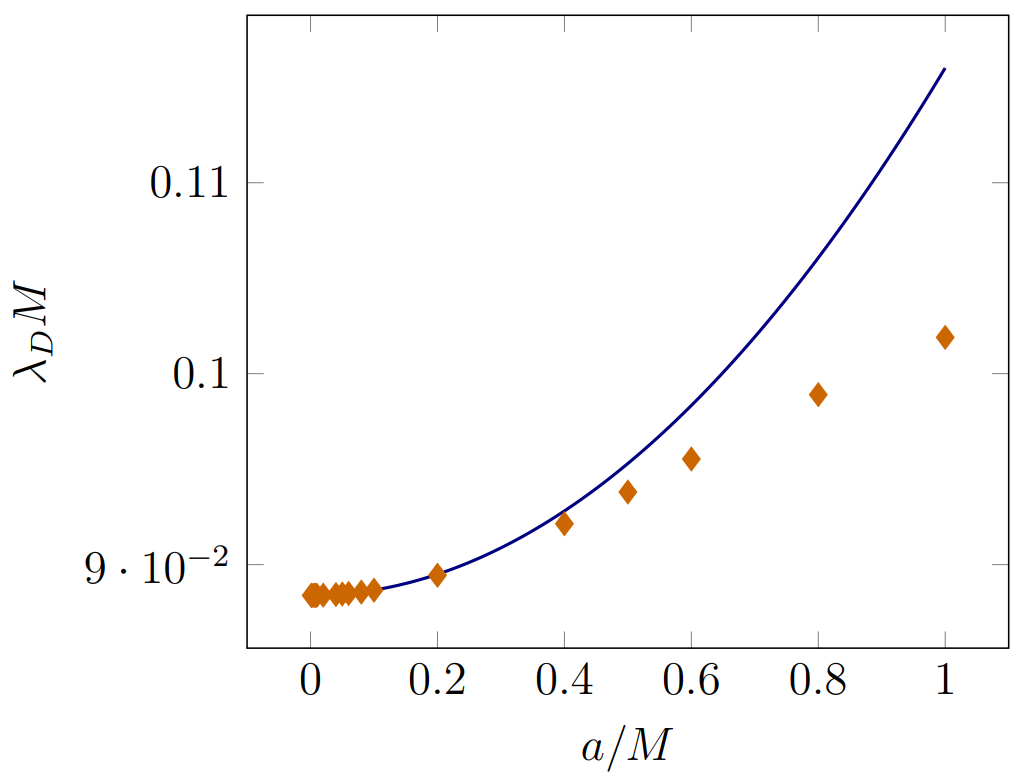}
    \caption{Comparison between the analytic prediction (blue solid line) for the Lyapunov exponent of the $D$-orbit in the small separation limit in Eq.~\eqref{eq:lyapunovD} and the numeric computation (orange marker) in Tabs.~\ref{tab:OrbParams} and~\ref{tab:OrbParamsD-small-sep}.  
}
    \label{fig:D-orbit-params-small-sep}
\end{figure}

    Given that the integral of $\cos2\theta$ and $\sin2\theta$ over $\pi\in[0,2\pi]$ vanishes, Eq.~\eqref{eq:lambda1pl} simplifies to
    \begin{equation}
        \Lambda_{+,1} = -e^{\sqrt{2}\pi} (\mathbf{w}_{+,0})^T\mathbf{K}_1^{(a)} \mathbf{v}_{+,0}\int_0^{2\pi}\d\theta^\prime  = \frac{3\pi e^{\sqrt{2}\pi}}{4\sqrt{2}}\,,
    \end{equation} with $\mathbf{K}_1^{(a)}$ explicitly given by
    \begin{equation}
         \mathbf{K}_1^{(a)} = \left(\begin{matrix}    
        & \Large \mathbf{0}&  & & \Large\mathbf{0}&\\
         0 &0 &0 &0 &1 &0 \\
         0 &\frac{3}{8} &0 &-\frac{1}{16} &0 &\frac{5M}{8} \\
         0 &0 &0 &0 &\frac{5}{32 M} &0 \\
    \end{matrix}\right)\,.
    \end{equation}
The largest Floquet multiplier is then
\begin{equation}\label{eq:Floquet-mult-D-small-sep}
    \Lambda_D = e^{\sqrt{2}\pi} \left(1+\frac{3\pi \epsilon}{4\sqrt{2}}\right)+\mathrm{O}(\epsilon^2)\,.
\end{equation} Finally, the  Lyapunov exponent follows from
\begin{equation}\label{eq:lyapunovD}
    \lambda_D = \frac{1}{T_D} \log |\Lambda_D| = \frac{1}{8\sqrt{2}M} \left(1+\frac{5\epsilon}{16}\right)+\mathrm{O}(\epsilon^2)\,,
\end{equation}
 where the period $T_D$ was obtained in Eq.~\eqref{eq:TD-Fermat}. 
The analytic prediction for the period~\eqref{eq:TD-Fermat} and the Lyapunov exponent~\eqref{eq:lyapunovD} are validated against the numerical computations in Tab.~\ref{tab:OrbParamsD-small-sep} in the small separation regime, and shown in Fig.~\ref{fig:D-orbit-params-small-sep}. We find good agreement with a relative error below 1\% up to $a/M\sim 0.4$, as expected. 

\subsection{Eikonal resonances for the $D$-orbit}
\label{sec:Eikonal-resonance-type D-small eps}
We now apply the BNF method introduced in Sec.~\ref{subsec:BNF} to the periodic meridian $D$-orbit in the small separation limit $\epsilon\ll1$. This determines the leading contributions to the local eikonal resonances. 
As explained, the $D$-orbit is particularly relevant since it probes the global geometry of the MP binary.

The affine geodesic Hamiltonian for the meridian motion in isotropic spherical coordinates is
\begin{equation}
    \mathcal{H} = \frac{1}{2} \left(-U^2 E^2+\frac{p_r^2+\frac{p_\theta^2}{r^2}}{U^2}\right)\,,
\end{equation} with $E=-p_t>0$. Solving the null constraint $\mathcal{H}=0$ for $E^2$ and expanding to leading order in $\epsilon$ gives the reduced auxiliary squared Hamiltonian 
\begin{equation}\label{eq:eff-H-D-orbit}
    \mathcal{Q}:= \mathcal{H}_t^2 =
U_0^{-4}
\left(p_r^2+\frac{p_\theta^2}{r^2}\right)
\left[
1-4\epsilon\frac{U_1}{U_0}
\right]+\mathrm{O}(\epsilon^2)\,.
\end{equation}  
On the reference orbit $\mathcal{Q}=E^2$. We first bring $\mathcal{Q}$ to normal form and subsequently take its positive square root to recover the Hamiltonian $\mathcal{H}_t$ generating coordinate-time evolution.~\footnote{Although $\mathcal Q$ and $\mathcal H_t$ have the same phase-space trajectories, the coordinate-time instability rate must be read from $\mathcal H_t$, rather than directly from $\mathcal Q$.}

The radial position of the $D$-orbit, obtained in Sec.~\ref{sec:D-orbit in small eps}, is
\begin{equation}
r_D(\theta)
=2M+\frac{5M\epsilon}{24}\bigl(3+\cos 2\theta\bigr)+\mathrm{O}(\epsilon^2)\,,
\end{equation} and the canonical momenta evaluated on this orbit and expanded to linear order in $\epsilon$ 
\begin{subequations}\label{eq:conjugate-momenta}
    \begin{align}\label{eq:conjugate-momenta:t}
        p_{r\, D} & = -\frac{5}{6}\epsilon E \sin 2\theta + \mathrm{O}(\epsilon^2)\\\label{eq:conjugate-momenta:theta}
        p_{\theta\, D} & = 8E M\left(1+\frac{\epsilon}{16} (1+3\cos 2\theta)\right) +\mathrm{O}(\epsilon^2)\,,
    \end{align}
\end{subequations} where we have used the usual definition for the canonical momenta $p_\mu=g_{\mu\nu} \d x^\nu/\d\tau$ in terms of an affine parameter $\tau$. 

The starting point of the BNF method assumes a Hamiltonian of the form Eq.~\eqref{eq:eff-H}, expressed in terms of longitudinal  action-angle variables $(\vartheta\,,J)$ and Taylor expanded around the transverse canonical variables $(x\,,p_x)=0$. Hence, first we need to introduce the action-angle variables $(x\,,p_x\,,\vartheta\,,J)$ and rewrite Eq.~\eqref{eq:eff-H-D-orbit} in terms of these variables. This is achieved through two steps: first, we transform $(r\,,p_r\,,\theta\,,p_\theta)$ to the intermediate canonical variables $(r, p_r, \alpha, I_\alpha)$, so that $I_\alpha$ agrees with the longitudinal action on the reference orbit (see Sec.~\ref{subsec:BNF}); second, we shift the radial position and momentum, so that the reference orbit lies at $x=0\,,p_x=0$. Since the shift is also dependent on the longitudinal variables, we need to introduce new longitudinal variables to preserve the canonical structure, yielding the canonical variables $(x, p_x,\vartheta, J)$ discussed in Sec.~\ref{subsec:BNF}.  
We start with the longitudinal sector, and introduce an auxiliary action variable $I_\alpha$ 
\begin{equation}\label{eq:I-vartheta-D}
    I_\alpha=\frac{1}{2\pi}\oint_\text{$D$} p_{\theta\,D}\,d\theta=8ME\left(1+\frac{\epsilon}{16}\right) + \mathrm{O}(\epsilon^2)\,,
\end{equation}
where we used Eq.~\eqref{eq:conjugate-momenta:theta}. The above expression is invertible to this perturbative order and yields an expression of the energy $E$ in terms of the action variable $I_\alpha$ as 
\begin{equation}\label{eq:E-I}
   8M E=I_\alpha\left(1-\frac{\epsilon}{16}
   \right)+\mathrm{O}(\epsilon^2).
\end{equation}

To construct the angle variable $\alpha$ associated to $I_\alpha$, we compute the generating function of type 2~\cite{goldstein1950classical}
\begin{equation}
S(\theta,I_\alpha)
=\int p_{\theta D}(\theta',I_\alpha)\,d\theta' =I_\alpha
\left[\theta+\frac{3\epsilon}{32}\sin 2\theta\right]+\mathrm{O}(\epsilon^2)\,.
\end{equation}
From this,
\begin{equation}
    \alpha
=\frac{\partial S}{\partial I_\alpha}
=\theta+\frac{3\epsilon}{32}\sin 2\theta
+\mathrm{O}\left(\epsilon^2\right)\,.
\end{equation} Inverting the previous expression to leading order in $\epsilon$, yields an expression for the coordinate angle $\theta$ in terms of the canonical angle $\alpha$
\begin{equation}\label{eq:theta-vartheta}
\theta
=\alpha-\frac{3\epsilon}{32}\sin 2\alpha
+\mathrm{O}\left(\epsilon^2\right)\,.
\end{equation} Substituting the expressions for the energy $E$~\eqref{eq:E-I} and coordinate angle $\theta$~\eqref{eq:theta-vartheta} in terms of the canonical variables $(\alpha\,,I_\alpha)$ in Eq.~\eqref{eq:conjugate-momenta:theta} yields 
\begin{equation}\label{eq:pthetaD-action-angles}
p_{\theta D}
=I_\alpha
\left(1+\frac{3\epsilon}{16}\cos 2\alpha\right)
+\mathrm{O}\left(\epsilon^2\right)\,.
\end{equation}
 Next, we introduce transverse canonical coordinates $(x\,,p_x)$ such that the $D$-orbit lies at $(x\,,p_x)=(0\,,0)$. Defining $R(\alpha)$ and $P(\alpha\,,I_{\alpha})$ as 
    \begin{subequations}
    \begin{align}
        R(\alpha) &\equiv r_{D}(\alpha)= 2M+\frac{5M\epsilon}{24}\bigl(3+\cos 2\alpha\bigr)+\mathrm{O}(\epsilon^2)\,,\\
        P(\alpha\,,I_\alpha) &\equiv p_{r\,D}(\alpha\,,I_\alpha) = -\frac{5\epsilon}{48M} I_\alpha \sin 2\alpha + \mathrm{O}(\epsilon^2)\,,
    \end{align}
    \end{subequations}
the canonical transformation $(r,p_r,\alpha,I_{\alpha})\to(x,p_x,\vartheta,J)$  is generated by 
\begin{equation}
 F(r,\alpha;p_x,J)
 =\alpha J+[r-R(\alpha)]  \left[p_x+P(\alpha,J)\right]\,
 \label{eq:D-centering-generator}
\end{equation} which mixes longitudinal and transverse variables.~\footnote{This is necessary for obtaining a canonical transformation to the desired perturbative order used in this paper.}
Since $R$ is independent of $J$ at leading order, we obtain
\begin{subequations}\label{eq:transformation}
    \begin{align}
        r&= x+R(\alpha)+\mathrm{O}(\epsilon^2)\,,\\
        p_r & = p_x + P(\alpha\,,J)+\mathrm{O}(\epsilon^2)\,,\\
        I_\alpha &= J-\frac{\partial R}{\partial \alpha} p_x+x \frac{\partial P}{\partial\alpha}+\mathrm{O}(\epsilon^2)\,,\\
        \vartheta & = \alpha +x\frac{\partial P}{\partial J}+\mathrm{O}(\epsilon^2)\,.
    \end{align}
\end{subequations} 
On the reference orbit, the longitudinal variables satisfy $I_\alpha = J+\mathrm{O}(\epsilon^2)$ and $\alpha = \vartheta +\mathrm{O}(\epsilon^2)$. 
 Substituting Eq.~\eqref{eq:transformation} (using Eqs.~\eqref{eq:theta-vartheta} and \eqref{eq:pthetaD-action-angles}) into the squared Hamiltonian in Eq.~\eqref{eq:eff-H-D-orbit}, expanding it as a Taylor series on the transverse variables to second order, and retaining only linear orders in $\epsilon$ yields
\begin{widetext}
   \begin{equation}
   \begin{split}
\mathcal{Q}&\equiv\mathcal{Q}^{(0)}+\epsilon\mathcal{Q}^{(1)}+\mathrm{O}(\epsilon^2\,,\rVert x\,,p_x\lVert^3)\\
&=\frac{J^2}{64M^2}
+\frac{p_x^2}{16}
-\frac{J^2}{512M^4}x^2\\
&+\epsilon\left[
\frac{p_x^2}{96}(3-\cos 2\vartheta)
-\frac{23J^2}{4096 M^4}x^2\cos 2\vartheta
-\frac{5J}{384M^2}xp_x\sin 2\vartheta
-\frac{J^2}{512 M^2}
\right]+\mathrm{O}(\epsilon^2\,,\rVert x\,,p_x\lVert^3)\,,
   \end{split}
   \end{equation}
\end{widetext}
where the term in the second line will be denoted by $\mathcal{Q}^{(0)}$ and the term in the third line by $\mathcal{Q}^{(1)}$, labeling the order of each term in $\epsilon$. 

We split the term $\mathcal{Q}^{(1)}$ into a secular part, which does not depend on the angle variable $\vartheta$, and an oscillating part
\begin{equation}
    \mathcal{Q}^{(1)}=\mathcal{Q}^{(1)}_{\text{sec}}+\mathcal{Q}^{(1)}_{\text{osc}}\,.
\end{equation} 
Following Sec.~\ref{subsec:BNF}, we eliminate the oscillatory part of $\mathcal{Q}^{(1)}$ by using a near-identity transformation generated by $W=W(x,p_x,\vartheta,J)$
, which produces
\begin{equation}
   \mathcal{Q}\to \mathcal{Q}^{(0)}+\epsilon\mathcal{Q}^{(1)}+\{\mathcal{Q}^{(0)},W\}+\mathrm{O}(\epsilon^2\,,\rVert x\,,p_x\lVert^3)\,.
\end{equation}
 $W=\epsilon W^{(1)}$ is chosen such that
\begin{equation}
   \mathcal{Q}^{(1)}_{\text{osc}}+\{\mathcal{Q}^{(0)},W^{(1)}\}=0\,.\label{homoleq0}
\end{equation}
It is not necessary to derive an explicit solution of the homological equation~\eqref{homoleq0}, as long as $W^{(1)}$ exists. By computing the Poisson bracket it becomes clear that a function of the form
\begin{equation}
    W^{(1)}=A(J,\vartheta)x^2+B(J,\vartheta)xp_x+C(J,\vartheta)p_x^2+D(J,\vartheta)
\end{equation}
allows to cancel $\mathcal{Q}^{(1)}_{\text{osc}}$ by leaving the secular part untouched (since there are no $\vartheta$-independent terms in the Poisson bracket). The net result is that we are left with $\mathcal{Q}$ averaged over one period (since $\int_0^{2\pi} \sin2\vartheta d\vartheta=\int_0^{2\pi} \cos2\vartheta d\vartheta=0$), namely
\begin{equation}
    \overline{\mathcal{Q}}=\frac{J^2}{64M^2}
+\frac{p_x^2}{16}
-\frac{J^2}{512M^4}x^2
+\epsilon\left[
\frac{p_x^2}{32}
-\frac{J^2}{512M^2}
\right]\,,
\end{equation} to leading order. Taking the square root of $\mathcal{Q}$
\begin{equation}
    \mathcal{H}_{t}=\sqrt{\bar{\mathcal{Q}}}=E\,,
\end{equation} keeping terms up to order $O(\epsilon\,,\rVert(x\,,p_x)\lVert^2)$, and rescaling $(x, p_x)$ to $(X, P_X)$, we define the hyperbolic action $I=\frac{1}{2}\left(P_X^2-X^2\right)$
 and obtain
\begin{equation}
    E= \frac{1}{8M}\left(1-\frac{\epsilon}{16}\right)J+\frac{1}{8\sqrt{2}M} \left(1+ \frac{5\epsilon}{16}\right)I +\mathrm{O}(\epsilon^2\,,\rVert x\,,p_x\lVert^3)\,.
\end{equation}
If we now quantize the action variables as $I=-i\hbar(n+1/2)$ and $J=\hbar(k+1/2)$, and set $E=\hbar\omega$, we get 
\begin{equation}
\label{freqsmallD}
\begin{split}
  \omega^D_{kn} &=\frac{1}{8M}\left(1-\frac{\epsilon}{16}\right)\left(k+\frac{1}{2}\right)\cr
  &-i\frac{1}{8\sqrt{2}M} \left(1+ \frac{5\epsilon}{16}\right)\left(n+\frac{1}{2}\right) +\mathrm{O}(\epsilon^2) \,.
\end{split}
\end{equation}
For $\epsilon=0$, we recover the result for the eikonal frequencies of an extremal Reissner-Nordstr\"om black hole of mass $2M$, as expected~\cite{Ferrari:1984zz,Onozawa:1995vu,Kokkotas:1999bd,Decanini:2010fz}. A finite separation between the two black holes results in a decrease of the real part of the frequency and an increase of the damping rate, compared to the extremal Reissner-Nordstr\"om case. The damping rate is more sensitive to the separation of the two black holes, as the relative correction to the Lyapunov 
exponent  is five times larger in magnitude than that to the orbital frequency. 
Note also that, at the order of accuracy employed here, the previous result can be surprisingly written as
\begin{equation}
    \label{eikD}
   \omega^D_{kn}=\left(k+\frac{1}{2}\right) \Omega_D-i \left(n+\frac{1}{2}\right)\lambda_D \,,
\end{equation} with $\Omega_D$ and $\lambda_D$ given in Eqs.~\eqref{eq:OmegaD} and~\eqref{eq:lyapunovD}, 
despite the orbit being non-circular and the underlying geodesic dynamics generally non-integrable. 

Moreover, in the limit $a=0$, the longitudinal action $J$ reduces to the magnitude of the total angular momentum. The quantum number $k$ therefore reduces to the usual angular momentum quantum number $l$. We will recover this identification in Sec.~\ref{sec:QNMs} from the analysis of the scalar wave equation.

Through this procedure, we have obtained the eikonal frequencies associated with the meridian-$D$ orbit of the MP spacetime in the small black hole separation limit. However, the identification of these eikonal frequencies with a branch of the QNM frequency spectrum of the MP spacetime has not yet been established. As stressed above, the QNM frequencies arise by the existence of nontrivial solutions of the linear perturbation equations about a black hole background with \emph{global} boundary conditions (ingoing on both horizons and outgoing at future null infinity), together with regularity at the symmetry axis. The eikonal resonances that we just derived are local properties of the $D$-orbit. 

For the MP spacetime the coexistence of the $S$, $E$, and $D$ families of null periodic orbits introduces additional unstable trapping structures.  It is therefore not evident whether the local properties of the $D$ orbit (and its eikonal resonances) approximate a branch of the QNM spectrum of the MP spacetime, or how these interactions between the meridian orbits could affect the global spectrum.  
In Sec.~\ref{sec:QNMs} we address these issues.
\section{Quasinormal modes in the small  separation limit}
\label{sec:QNMs}
In Sec.~\ref{sec:Eikonal-resonance-type D-small eps} we obtained the eikonal resonances associated with the $D$-orbit in the small separation limit of the two extremal black holes in the MP geometry. While determining the complete QNM spectrum of the MP geometry is beyond the scope of this work, in the following we address whether these eikonal resonances could approach a branch of the global QNM spectrum of the MP spacetime. 

Answering this question is subtle for two reasons: i) the existence of the different unstable trapping orbits $S$, $E$ and $D$, even when restricting the analysis to the meridian plane, can give rise to a  resonant cavity structure with waves interacting with the different orbits and ii) imposing ingoing boundary conditions on both horizons requires working with a coordinate system where both horizons are resolved. As a result, it is not intuitive whether the eikonal resonances of the $D$-orbit should approach a branch of the QNM spectrum in the eikonal limit. To tackle these subtleties, we restrict our analysis once more to the small separation regime $\epsilon\ll1$ where, as we will see, both of these issues become tractable because a natural separation of scales arises.

\begin{figure}[!]
    \centering
    \includegraphics[width=0.95\linewidth]{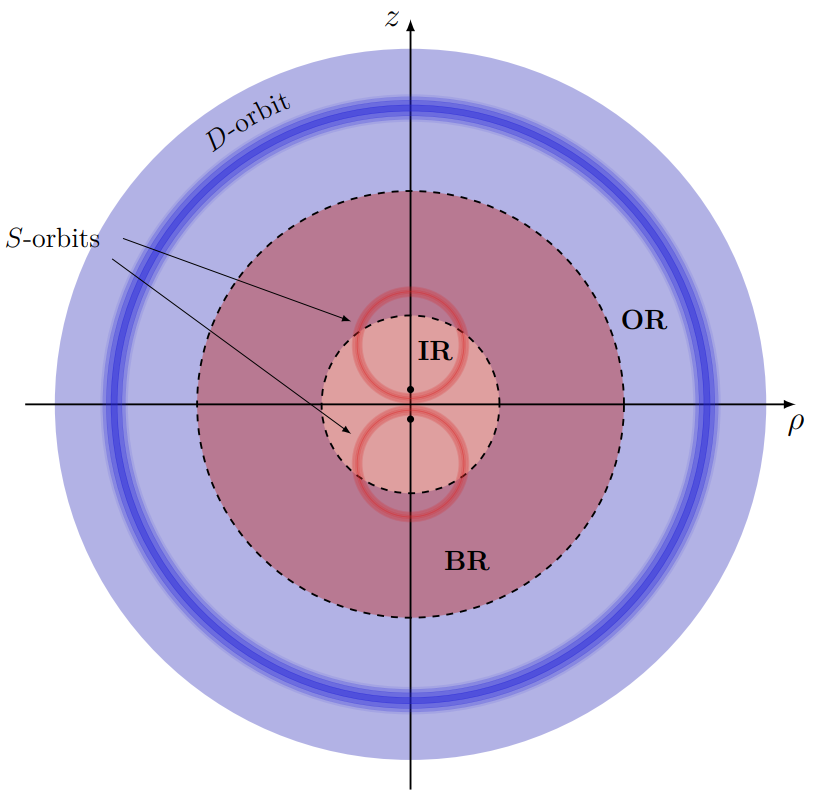}
    \caption{Schematic representation a of a snapshot of the MP spacetime in the meridian plane. The two punctures are located symmetrically about the origin on the $z$ axes. The three regions, \emph{outer} (OR), \emph{buffer} (BR), and \emph{inner} (IR) are shaded in blue, purple, and red respectively. The $D$ and $S$-orbits are represented in blue and red. Within this limit, the $D$ ($S$) orbit remains in the outer (inner/buffer) region.
    }
    \label{fig:three-regions}
\end{figure}

In the limit of small black hole separations, we can identify two independent length scales in our setup: the distance $a$ of the black holes from the middle point, and the mass scale $M$ of the black holes, with $a\ll M$.  This naturally gives rise to three distinct regions: An \emph{outer region} where $r\gg a$ (including $r\sim M$) and the geometry is almost that of an extremal Reissner-Nordstr\"om black hole of mass $2M$; an \emph{inner region} where $r\ll M$ (including $r\sim a$), and the two horizons can be resolved;
and a \emph{buffer region} for $a\ll r\ll M$  where the inner and outer asymptotic descriptions overlap and the geometry looks like the throat of an extremal Reissner-Nordstr\"om black hole. In terms of the dimensionless separation parameter $\epsilon$ the three regions are defined as 
\begin{equation*}
    \begin{split}
        &\textbf{Outer region: } \quad \frac{r}{M} \gg \sqrt{\epsilon}\\
        & \textbf{Buffer region: } \quad 1\gg \frac{r}{M} \gg \sqrt{\epsilon}\\
        &\textbf{Inner region: } \quad \frac{r}{M}\ll 1 
    \end{split}
\end{equation*} and shown in Fig.~\ref{fig:three-regions}. 

The $D$-orbit is located within the outer region since $r_D\sim 2M$, while the $S$- and $E$-orbits are confined 
to much smaller radial distances, as found numerically in Sec.~\ref{subsec:numerical-results}.~\footnote{
The $S$ and $E$-orbits extend into the buffer region, reaching the radial distance $r\sim\mathrm{O}(\sqrt{a M})$.}
Notice that in both the outer and buffer regions, we can work with the multipolar representation of the gravitational potential $U(r,\theta)$ in Eq.~\eqref{eq:U:outer}. In the inner region, one would need both the expansion in Eq.~\eqref{eq:U:outer} and~\eqref{eq:U:inner} depending on whether $r/M \lessgtr \sqrt{\epsilon}$. These three  regions will play an important role in the discussion that follows.

In Sec.~\ref{subsec:QNM-timescales} we investigate  the causal propagation of waves between the outer and inner regions. We show that for sufficiently small separations, radiation initially localized near the $D$-orbit can exhibit a resonant response before any radiation scattered back from the inner region can return. 
Consequently, the influence of scattering in the inner region on the exterior response is increasingly delayed  in this limit.  
Motivated by this separation of timescales, in Sec.~\ref{subsec:QNM-computation-WKB} we construct an effective exterior spectral problem by imposing non-reflecting boundary conditions on the buffer region, without the need of detailing the precise scattering problem in the inner region.  This allows an analysis of the propagation of a massless, neutral scalar field on the MP spacetime with outgoing boundary conditions at infinity and non-reflecting boundary conditions in the buffer region.  Within this approximation, we compute the linear order correction to the eikonal resonances in the eikonal limit and discuss whether these frequencies can be related with the global QNM spectrum.

\subsection{A heuristic view on the effective exterior spectrum}
\label{subsec:QNM-timescales}
In Sec.~\ref{subsec:numerical-results}, we found that in the $\epsilon\ll1$ limit there is a geometrical separation between the $D$-orbit and the $S$ and $E$ orbits. However, there is a priori no causal nor dynamical separation between them. In the following, we investigate the existence of a regime in which the $D$-orbit is dynamically isolated from the $S$- and $E$-orbit, by estimating the delay with which radiation scattered back from the region resolving the two horizons can reach the vicinity of the $D$-orbit. If such a regime existed,  the resonance frequencies $\omega_{kn}^D$ we found in Eq.~\eqref{eikD} 
in the small separation limit, could be a good approximation for a branch of the QNM spectrum of the MP spacetime.

  The $D$-orbit lies in the outer region while both the $S$ and $E$-orbits are confined to 
much smaller values of the radial coordinate. 
The inner region comprises the neighborhood outside the two horizons at a coordinate distance $r\sim\mathrm{O}(a)$, while taking the limit
$
  a/M\to 0
$.~\footnote{The inner region can be described using the rescaled coordinate $\widetilde r=r/a$
that
is kept  fixed while taking the limit $a/M\to0$.}

In the buffer region, $a\ll r\ll M$, both $a/r$ and $r/M$ are small, and the gravitational potential can be approximated as $ U\simeq\frac{2M}{r}$. As a result,  the geometry of the buffer region becomes approximately that of $AdS_2\times S^2$
\begin{equation}
  \d s^2\simeq
  -\frac{r^2}{4M^2}\d t^2
  +\frac{4M^2}{r^2}\d r^2
  +4M^2\d\Omega^2\,,
\end{equation}  and the buffer region looks like a tube of radius $2M$ with a very long  throat as $a\to0$. 

For future-directed null curves within the meridian plane $\phi=0$, the coordinate time differential satisfies
\begin{equation}
  \d t=U^2\,\sqrt{\d r^2+r^2\d \theta^2}\ge U^2\ |\d r|\,. 
\end{equation} 
Moreover, from Eq.~\eqref{eq:potential-shp} we have that 
\begin{equation}
    U\ge\frac{2M}{r+a}\,.
\end{equation}
This can be used to estimate a lower bound on the time that a massless neutral particle takes to travel from $r_{\mathrm{in}}$ in the inner region to a fixed $r_0$ in the buffer region:
\begin{equation}
\label{time}
  \Delta T_{r_{\mathrm{in}}\to r_0}
  =\int_{r_{\mathrm{in}}}^{r_0}dt
\ge 4M^2\left[\frac{1}{r_{\mathrm{in}}+a}-\frac{1}{r_0+a}\right]\,.
\end{equation}
Choosing $r_{\mathrm{in}}$ to be a radial distance of $\mathrm{O}(a)$, outside the two horizons and using that in the buffer region $a\ll r_0$, we see that the lower bound in the previous equation grows as $\frac{ M^2}{a}$ for $a/M\to 0$ with $M$ fixed. 
Therefore, radiation initially localized near the $D$-orbit that reaches down to $r\sim\mathrm{O}(a)$, requires a parametrically very long time to return to the outer region. 
In contrast, the characteristic damping timescale of the resonances associated with the $D$-orbit (see Eq.~\eqref{eq:lyapunovD}) remains of order $M$. Consequently, an asymptotic observer would measure an increasingly large time delay for waves scattered back from the inner region as the separation between the black holes decreases. 

Hence, for sufficiently small separations, radiation initially localized near the $D$-orbit can exhibit a resonant response before any radiation scattered back from the inner region can return. This motivates that we can effectively describe a spectral problem for an asymptotic observer by imposing an effective non-reflecting boundary condition in the buffer region, without the need of knowing the details about the precise scattering problem in the inner region. This simplification makes solving the outer spectral problem  on the MP background tractable, as we will see in Sec.~\ref{subsec:QNM-computation-WKB}.

\subsection{Obtaining the effective exterior spectrum}
\label{subsec:QNM-computation-WKB}
 As argued in Sec.~\ref{subsec:QNM-timescales}, the separation of timescales governing wave propagation in the small black hole separation limit motivates the formulation of an effective exterior spectral problem, with outgoing boundary conditions at infinity and non-reflecting boundary conditions in the buffer region. 
 
 Throughout both the outer and buffer regions, the gravitational potential admits the multipolar expansion given in Eq.~\eqref{eq:U:outer}, provided that $r\gg a$. We can therefore treat both regions within the same perturbative framework. 
 Given that we restrict our analysis to the small black hole separation limit, a second-order perturbative analysis in the separation is enough to obtain the eikonal exterior spectrum and their leading order correction in $\epsilon$. 

In the following, we address the effective spectral problem on the outer and buffer regions of the MP spacetime by studying the propagation of a massless, neutral scalar field. The scalar field is of the form
\begin{equation}
    \varphi(t,r,\theta,\phi)=e^{im\phi-i\omega t}\Phi(r,\theta)
\end{equation} given the axisymmetry and static nature of the MP spacetime with two black holes.  The Klein-Gordon equation hence reads 
\begin{equation}
\label{KGFarPhi}
\begin{aligned}
\Box \varphi  = &
\frac{e^{im\phi-i\omega t}}{U(r\,,\theta)^2}\Bigg[\partial_r^2+\frac{2}{r}\partial_r +\omega^2 U^4(r,\theta)
\\
&\quad+\frac{1}{r^2}\left(\partial_\theta^2
+\cot\theta\,\partial_\theta\right)
-\frac{m^2}{r^2\sin^2\theta}\Bigg]
\Phi(r,\theta)=0\,,
\end{aligned}
\end{equation} where $\Box=g^{\mu\nu}\nabla_\mu\nabla_\nu$ is the D'Alembertian operator. Eq.~\eqref{KGFarPhi} is in general non-separable. However, in the small separation limit, the function $U(r\,,\theta)$ can be expressed as in Eq.~\eqref{eq:U-perturbative} to leading order. To ensure a consistent perturbative treatment, we similarly expand the frequencies $\omega$ and the scalar field $\Phi(r\,,\theta)$ to linear order as 
\begin{subequations}
    \begin{align}
        \omega &= \omega_{(0)} + \epsilon \,\omega_{(1)} + \mathrm{O}(\epsilon^2)\\
        \Phi(r\,,\theta) &= \Phi^{(0)}(r\,,\theta) + \epsilon\,\Phi^{(1)}(r\,,\theta) + \mathrm{O}(\epsilon^2)\,.
    \end{align}
\end{subequations} 
To leading order, $U_0(r)$ does not depend on $\theta$ and yields a separable Klein-Gordon equation, as expected in the case of an extremal Reissner-Nordstr\"om spacetime. The full spectral problem for an uncharged scalar field in the Reissner-Nordstr\"om spacetime has been extensively discussed in previous work (see e.g. Refs.~\cite{Ferrari:1984zz,Onozawa:1995vu,Kokkotas:1999bd,Decanini:2010fz}), so we shall be brief. In the Reissner-Nordstr\"om spacetime, the separability of the Klein-Gordon equation allows to express the function $\Phi^{(0)}(r\,,\theta)$ as
\begin{equation}\label{eq:Phi0}
    \Phi_{lmn}^{(0)}(r\,,\theta) =\frac{R_{lmn}^{(0)}}{r U_0(r)} P_l^m(\cos\theta)
\end{equation} where $P_l^m$ are the associated Legendre polynomials and the $l\,,m$ indices are the angular indices appearing from the separation of variables and requiring certain regularity of the scalar field. The index $n$ is the overtone number that arises when imposing outgoing (ingoing) boundary conditions at spatial infinity (horizon).  
For an in-depth calculation, see~\cite{Kokkotas:1999bd}. To simplify the analysis, we restrict ourselves to axisymmetric scalar perturbations and hence set $m=0$ for the rest of the analysis.  

The radial function $R_{l0n}^{(0)}$ satisfies the homogeneous ordinary differential equation
\begin{equation}\label{eq:L0-operator}
    \mathrm{L}^{(0)}_{l;ln} R^{(0)}_{l0n} \equiv\left[\frac{\d^2}{\d r_*^2}+\omega_{(0)ln}^2-V^l_{\text{eff}\, (0)}\right]R^{(0)}_{l0n}=0 
\end{equation} where the first index in $\mathrm{L}_{l;ln}^{(0)}$ labels the index in $V_{\text{eff}(0)}^l$, and the two second indices those on $\omega_{(0)ln}$,  $r_*$ is the tortoise coordinate 
\begin{equation}\label{eq:tortoise-RN}
    r_* = r-\frac{4M^2}{r}+4M\ln\frac{r}{2M}\,,
\end{equation} defined in the usual way $\frac{\d  r_*}{\d r} =U_0^2$ for the extremal Reissner-Nordstr\"om spacetime and $V_{\text{eff}}^l$ is the effective potential
\begin{equation}
    V^l_{\text{eff}\, (0)}=\frac{l(l+1)}{r^2U_0^4(r)}+\frac{4M}{r^3U_0^6(r)}\,.
\end{equation}

The spherical symmetry of the Reissner-Nordstr\"om spacetime makes the QNM frequencies independent of the quantum number $m$. To compute the perturbative corrections to the QNM frequencies $\omega_{lmn}^{(1)}$ we need to take into account that since the spacetime is no longer spherically symmetric the frequencies can obtain an extra dependence on the quantum number $m$. However, the axisymmetry of the MP solution makes it possible to focus only on the $m=0$ sector. 

Schematically, the correction to the scalar field satisfies an equation of the form 
\begin{equation}\label{eq:inhomogeneous}
    \widehat{\Box}_{(0)} \Phi_{l0n}^{(1)}=-\widehat{\Box}_{(1)} \Phi_{l0n}^{(0)}\,,
\end{equation} where 
\begin{subequations}
    \begin{align}
        \widehat{\Box}_{(0)} &= \partial_r^2+\frac{2}{r}\partial_r +\omega_{(0)ln}^2 U_0^4(r)+\frac{1}{r^2}\left(\partial_\theta^2
+\cot\theta\,\partial_\theta\right)\,,\\
  \widehat{\Box}_{(1)} &= 2 \omega_{(0)ln} U_0^3 \left(2\omega_{(0) ln} U_1 +\omega_{(1)l0n} U_0\right)\,.
    \end{align}
\end{subequations} The right-hand-side of Eq.~\eqref{eq:inhomogeneous} acts as a source for the $\Phi^{(1)}_{l0n}$ function, and contains a term proportional to $U_1(r\,,\theta)$, which was given in Eq.~\eqref{eq:U-perturbative}. When acting on the leading order solution $\Phi_{l0n}^{(0)}$ in Eq.~\eqref{eq:Phi0}, we will then encounter terms on the right-hand-side of the form $P_l(\cos\theta) P_2(\cos\theta)$. This product of Legendre functions can be expanded in terms of single Legendre polynomials using the usual product expansion~\cite{gradshteyn2015}, which in our case simplifies to 
\begin{equation}
    P_2(x) P_l(x) = C_l^+ P_{l+2}(x)+ C_l^0 P_l(x) +C_l^- P_{l-2}(x)\,,
\end{equation} where we have used the shortcut notation $x=\cos\theta$, and defined the constants
\begin{subequations}
    \begin{align}
        C_l^+&\equiv \frac{3(l+1)(l+2)}{2(2l+1)(2l+3)}\,,\\
         C_l^0& \equiv \frac{l(l+1)}{(2l-1)(2l+3)}\,,\\
         C_l^-&\equiv\frac{3l(l-1)}{2(2l+1)(2l-1)}\,.
    \end{align}
\end{subequations}
This form of the source, with mode-mixing of harmonic modes, indicates that the scalar function $\Phi^{(1)}_{l0n}(r\,,\theta)$ is non-separable as a simple product of two functions, each depending only on either $r$ or $\theta$. However, given that only Legendre polynomials appear, it is reasonable to use an ansatz of the form
\begin{equation}\label{eq:Phi1}
    \Phi^{(1)}_{l0n}(r\,,\theta) =\sum_{j=0}^\infty \frac{R^{(1)}_{j;l0n}}{r U_0(r)} P_j(\cos\theta)\,. 
\end{equation} 

Inserting the ansatz for $\Phi_{l0n}^{(1)}$ in Eq.~\eqref{eq:inhomogeneous} yields explicitly
\begin{widetext}
    \begin{equation}
    \begin{split}
        \sum_{j=0}^\infty \mathrm{L}^{(0)}_{j;ln} R^{(1)}_{j;l0n} P_j(\cos\theta) =& -2 \omega_{(0)ln} \frac{R_{l0n}^{(0)} }{U_0}\left[\left(\omega_{(1)l0n}U_0 + 4\omega_{(0)ln} \frac{M^3}{r^3} C_l^0\right)P_l(\cos\theta)\right. \\&\left.+4\omega_{(0)ln}\frac{M^3}{r^3}\left(C_l^+ P_{l+2}(\cos\theta) +C_l^- P_{l-2}(\cos\theta)\right)\right]\,,
        \end{split}
    \end{equation}
\end{widetext}
where we have used the operator $\mathrm{L}^{(0)}_{j;ln}$ defined in Eq.~\eqref{eq:L0-operator}. This differential equation can be reduced to three purely radial ordinary differential equations by exploiting the orthogonality properties of the Legendre polynomials. Multiplying both sides by $\sin\theta P_s(\cos\theta)$ and integrating between $[0\,,\pi]$ yields the following four differential equations for different values of $s$
    \begin{subequations}
    \label{eq:decoupled-R-eqs}
        \begin{align}
    &\mathrm{L}_{s;ln}^{(0)}R^{(1)}_{s;l0n} = 0 \qquad \text{for }s\neq l\,, l\pm2\\
          &\mathrm{L}^{(0)}_{l;ln} R_{l;l0n}^{(1)}  = -2\omega_{(0)ln} R^{(0)}_{ln} \left(\omega_{(1)l0n}+\frac{4\omega_{(0)ln}M^3}{r^3U_0} C_l^0\right)\\
         &\mathrm{L}^{(0)}_{l+2;ln} R_{l+2;l0n}^{(1)} = -8\frac{\omega_{(0)ln}^2 M^3}{r^3 U_0} R^{(0)}_{ln}C_l^+\\
          &\mathrm{L}^{(0)}_{l-2;ln} R_{l-2;l0n}^{(1)} = -8\frac{\omega_{(0)ln}^2 M^3}{r^3 U_0} R^{(0)}_{ln}C_l^-\,.
    \end{align}
\end{subequations}
Notice that the frequency correction $\omega_{(1)l0n}$ appears only in the diagonal sector, i.e., for $s=l$. The off-diagonal terms describe the mixing between the parent Reissner-Nordstr\"om mode and the neighboring $l\pm2$ harmonics. 

Provided that the parent extremal Reissner-Nordstr\"om resonance is isolated within the  $m=0$ sector, the off-diagonal harmonics affect the eigenfunction at linear order in $\epsilon$, but can only feed back into the diagonal equation at higher orders. 
Consequently, to compute the linear correction to the resonance frequencies, it is sufficient to solve the diagonal radial equation.  
To do so, we sum Eq.~\eqref{eq:L0-operator} with the diagonal term in Eq.~\eqref{eq:decoupled-R-eqs}, which can be rewritten as an effective differential equation of the form~\eqref{eq:L0-operator} with a correction to the effective potential 
\begin{equation}\label{eq:wave-eq-eff}
    \left[\frac{\d^2}{\d r_*^2} +\omega_{l0n}^2 -V^{ln}_{\text{eff}}\right] R_{l0n}+\mathrm{O}(\epsilon^2)=0
    \end{equation} where $ R_{l0n} =  R_{ln}^{(0)} + \epsilon  R_{l;l0n}^{(1)}$, $\omega_{l0n}=\omega_{(0)ln}+\epsilon\omega_{(1)l0n}$, and $V^{ln}_{\text{eff}}=V^{l}_{(0)\text{eff}}+\epsilon V^{ln}_{(1)\text{eff}}$. The equality above holds up to linear order in $\epsilon$.  
The perturbation to the effective potential is explicitly
\begin{equation}  \label{eq:Veff1}  V^{ln}_{(1)\text{eff}} = -8\omega_{(0)ln}^2\frac{M^3}{r^3 U_0} C_l^0\,.
\end{equation} 

Although Eq.~\eqref{eq:wave-eq-eff} could in principle be used to compute the eikonal resonances through a WKB method, the explicit dependence of the correction to the effective potential~\eqref{eq:Veff1} on the complex frequency $\omega_{(0)ln}$ complicates the analysis. Hence, before applying the method, it is convenient to reformulate the radial equation in terms of a real, frequency-independent effective potential. 

To this end, we first express Eq.~\eqref{eq:wave-eq-eff} in terms of the isotropic radial coordinate $r$. Introducing the effective gravitational potential
\begin{equation}\label{eq:Ubar}
    \bar{U}_l(r) = U_0(r)+2\epsilon\frac{M^3}{r^3} C_l^0\,,
\end{equation} and using the fact that $\omega_{(0)ln}^2$ can be replaced by $\omega_{l0n}^2$ in Eq.~\eqref{eq:Veff1} up to $\mathrm{O}(\epsilon^2)$, the radial wave equation can be rewritten as 
\begin{equation}
\label{eq:wave-eq-eff-2}
     \left[\frac{\d^2}{\d r^2} +\frac{4M}{r^2U_0} \frac{\d }{\d r} +\bar{U}_l^4 \omega_{l0n}^2-U_0^4V_{(0)\text{eff}}^{l}\right] R_{l0n} =\mathrm{O}(\epsilon^2)\,.
 \end{equation} where we have absorbed the frequency-dependent correction into $\bar{U}_l$. 

We can bring Eq.~\eqref{eq:wave-eq-eff-2} back into a Schr\"odinger-like form by simultaneously transforming the dependent and independent variables as
 \begin{equation}\label{eq:transformation2}
    R_{l0n} = \frac{U_0}{\bar{U}_l} \bar{R}_{l0n}\,,\quad \frac{\d \bar{r}_*}{\d r} = \bar{U}_l^2\,.
\end{equation} The modified tortoise coordinate $\bar{r}_*$ is related to the Reissner-Nordstr\"om tortoise coordinate in Eq.~\eqref{eq:tortoise-RN} through
\begin{equation}
    \bar{r}_* = r_* -2\epsilon C_l^0\frac{M^3}{3r^3} (3r+{4M})+\mathrm{O}(\epsilon^2)\,.
\end{equation}

Under the transformation in Eq.~\eqref{eq:transformation2}, the first-order radial derivatives cancel identically, yielding 
\begin{equation}\label{eq:wave-eq-3}
    \left[\frac{\d^2}{\d \bar{r}_*^2} +\omega_{l0n}^2 - \bar{V}_l\right]\bar{R}_{l0n} = 0\,,
\end{equation} where the new effective potential is now manifestly real and independent of $\omega_{(0)ln}$
\begin{equation}\label{eq:Vbarl}
    \bar{V}_l = \frac{l(l+1)}{r^2 \bar{U}_l^4} + \frac{4M}{r^3 \bar{U}_l^6} +8\epsilon \frac{C_l^0 M^3 (M+3r)}{r^6 \bar{U}_l^6} + \mathrm{O}(\epsilon^2)\,.
\end{equation}

Notice that both the effective potential $\bar{V}_l$ and the modified tortoise coordinate $\bar{r}_*$ reduce to their respective Reissner-Nordstr\"om expressions in the $\epsilon\to 0$ limit.

Through this procedure, we have shown that the non-separability of the scalar wave equation can be treated perturbatively by expanding the perturbed eigenfunction in Legendre polynomials~\eqref{eq:Phi1}. 
At linear order in $\epsilon$, the frequency correction  $\omega_{(1)l0n}$ can be obtained from an effective radial equation for the diagonal sector $R_{l;l0n}^{(1)}$ with a modified effective potential, without explicitly solving for the off-diagonal components of the perturbed eigenfunction. 
This simplification 
will allow us to obtain the correction to the frequency $\omega_{(1)l0n}$ in the eikonal limit using the usual WKB method on Eq.~\eqref{eq:wave-eq-3}, as we discuss below.  However, we would like to remark that we don't expect this simplification to extend to higher orders in $\epsilon$, at which the different harmonic components can feed back into the diagonal equation. 
In more general settings, the eikonal resonance may instead be investigated using methods such as the BNF employed in 
Sec.~\ref{sec:Eikonal-resonance-type D-small eps}.

In Sec.~\ref{subsubsec:bdy}, we discuss the boundary conditions for the effective radial equation~\eqref{eq:wave-eq-3}, and in Sec.~\ref{subsubsec: WKB}, we employ the  WKB method to compute the  leading eikonal contribution to the  frequency correction $\omega_{(1)l0n}$. 
\subsubsection{Boundary conditions}
\label{subsubsec:bdy}
Having obtained a Schr\"odinger-like equation~\eqref{eq:wave-eq-3} for the diagonal sector of the scalar perturbation, we now formulate the boundary conditions defining the effective exterior spectral problem. 

Focusing first on the asymptotic behavior of $\bar{R}_{l0n}$ towards spatial infinity, we expand  the effective potential in Eq.~\eqref{eq:Veff1} in the limit $r\to\infty$, which, to leading order, yields 
\begin{equation}
    \bar{V}_l = \frac{l(l+1)}{r^2}+\mathrm{O}(r^{-3})\,.
\end{equation} Hence, as in the extremal Reissner-Nordstr\"om case, the effective potential vanishes asymptotically  $\bar{V}_l\to0$. In this limit,    Eq.~\eqref{eq:wave-eq-3} admits two independent asymptotic solutions corresponding to incoming and outgoing radiation. We select the outgoing solution
\begin{equation}\label{eq:bdy-outward}
    \bar{R}_{l0n} \sim e^{i\omega_{l0n}\bar{r}_*}\quad \text{as }\quad \bar{r}_* \to\infty\,.
\end{equation} Notice that as $r\to\infty$, the modified tortoise coordinate $\bar{r}_*$ approaches the tortoise coordinate of the Reissner-Nordstr\"om spacetime $r_*$, which   approaches $r$, and so $\lim_{r\to\infty} \bar{r}_*=r$. 

The formulation of the inner boundary condition is more subtle. As discussed in Sec.~\ref{subsec:QNM-timescales}, the separation of propagation timescales motivates neglecting radiation scattered back from the inner region towards the buffer region when describing the early-time resonant response. We therefore model the transmission of radiation into the inner region by imposing non-reflecting boundary conditions in the buffer region. 

To do so, we analyze the behavior of the effective potential in Eq.~\eqref{eq:Veff1} in the buffer region $1\gg r/M\gg \sqrt{\epsilon}$. In this regime, Eq.~\eqref{eq:Ubar} can be written as
\begin{equation}
    \bar{U}_l =\frac{2M}{r} \left(1+\frac{r}{2M} + \epsilon C_l^0 \frac{M^2}{r^2}\right)\simeq \frac{2M}{r}\,.
\end{equation}

Consequently, in the eikonal limit $l\gg1$, the leading contribution to the effective potential in the buffer region takes the form
\begin{equation}
    \bar{V}_l\simeq \frac{r^2}{16M^4} \left(l+\frac{1}{2}\right)^2\,.
\end{equation} Comparing this expression with the leading eikonal frequency of the Reissner-Nordstr\"om spacetime, we find~\footnote{We assume that $\epsilon$ is small enough so that this approximation is valid and restrict our analysis to the part of the buffer region where it is satisfied. } 
\begin{equation}\label{eq:approximation-in-buffer}
    \frac{\bar{V}_l}{\omega_{(0)ln}^2}\simeq 4\left(\frac{r}{M}\right)^2\ll1\,.
\end{equation} Hence, in the buffer region, the effective potential is small compared with the characteristic frequency squared of the waves associated with the outer potential barrier. Defining
\begin{equation}\label{eq:Q}
    Q(r) \equiv \omega_{l0n}^2 -\bar{V}_l(r)\,,
\end{equation}
we impose a non-reflecting boundary condition in the buffer region by selecting the inward propagating WKB solution 
\begin{equation}\label{eq:sol-buffer}
    \bar{R}_{l0n} \sim Q^{-1/4} \exp\left(-i\int^{\bar{r}_*}\d s \sqrt{Q(s)}\right)\,.
\end{equation} Since in this limit Eq.~\eqref{eq:approximation-in-buffer} is satisfied, Eq.~\eqref{eq:Q} becomes $Q\simeq \omega_{l0n}^2$, and the solution in Eq.~\eqref{eq:sol-buffer}  reduces to a wave propagating towards smaller radii,
\begin{equation}\label{eq:bdy-inward}
    \bar{R}_{l0n}\sim e^{-i\omega_{l0n}\bar{r}_*} \quad \text{as }\quad \frac{r}{M}\ll1\,.
\end{equation}
Equations~\eqref{eq:bdy-outward} and~\eqref{eq:bdy-inward} therefore define an effective spectral problem in which radiation can escape from the vicinity of the outer potential barrier both towards infinity and the inner region, without an incoming component from either side.

\subsubsection{A WKB analysis}
\label{subsubsec: WKB}

Having established the boundary conditions for the exterior spectral problem, we employ the WKB method to obtain the leading order correction to the eikonal resonances in the limit of small black hole separation.
 
The leading order, the WKB quantization condition reads~\cite{IyerWill1}
\begin{equation}\label{eq:quantization-condition}
    \frac{Q_0}{\sqrt{2Q_0^{\prime\prime}}} = -i\left(n+\frac{1}{2}\right)\,,
\end{equation} where $Q_0$ and $Q_0^{\prime\prime}$ denote the function $Q$ and its second derivative with respect to the modified tortoise coordinate $\bar{r}_*$ evaluated at the maximum of the effective potential $\bar{V}_l$.

To evaluate these quantities, we first determine the location of the maximum of $\bar{V}_l$, which is shifted by $\mathrm{O}(\epsilon)$ with respect to the location of the photon orbit of the Reissner-Nordstr\"om spacetime 
\begin{equation}\label{eq:shift}
    r_{\text{peak}} = 2M + \epsilon\delta r+\mathrm{O}(\epsilon^2)\,.
\end{equation}The correction to the potential peak is found by linearizing  $\partial_r \bar{V}_{l} = 0$ about $\epsilon$
\begin{equation}
    \delta r = \frac{5Ml(l+1)}{8l(l+1)+6} \approx \frac{5}{8} M\,. 
\end{equation} The second approximate equality follows from taking the eikonal limit $l\gg 1$ while keeping $n\ll l$ fixed. Interestingly, the correction to the location of the potential peak coincides with the secular average of the correction we found for the $D$-orbit in Eqs.~\eqref{eq:r-Dorbit} and~\eqref{eq:f}.

Evaluating $Q$ and its second derivative with respect to $\bar{r}_*$ at $r=r_{\text{peak}}$, and expanding to linear order in $\epsilon$, we obtain
\begin{subequations}
    \begin{align}
        Q_0&\simeq \omega_{l0n}^2-\frac{\left(l+\frac{1}{2}\right)^2}{64M^2}\left(1-\frac{\epsilon}{8}\right)\,,\\
        Q_0^{\prime\prime} &\simeq \frac{\left(l+\frac{1}{2}\right)^2}{4096M^4} \left(1+\frac{\epsilon}{2}\right)\,,
    \end{align}
   \end{subequations}
    where we have only retained the leading order contribution in the eikonal limit. 

    Substituting these expressions in the quantization condition~\eqref{eq:quantization-condition}, and expanding to leading order in $\epsilon$, we obtain
    \begin{equation}
    \omega_{l0n}^2\simeq{}
    \frac{\left(l+\frac{1}{2}\right)^2}{64M^2}
    \left(1-\frac{\epsilon}{8}\right)
    -i\frac{\left(n+\frac{1}{2}\right)\left(l+\frac{1}{2}\right)}{32\sqrt{2}M^2}
    \left(1+\frac{\epsilon}{4}\right)\,.
\end{equation} Finally, expanding the square root in the eikonal limit $l\gg 1$ at fixed overtone number $n$, we obtain to leading order in $\epsilon$
\begin{equation}\label{eq:w-QNM}
 \omega_{l0n} \simeq \frac{\left(l+\frac{1}{2}\right)}{8M} \left(1-\frac{\epsilon}{16}\right) - i\frac{\left(n+\frac{1}{2}\right)}{8\sqrt{2}M} \left(1+\frac{5\epsilon}{16}\right)\,.   
\end{equation} 
Using that $\omega_{l0n} = \omega_{(0)ln} + \epsilon \omega_{(1)l0n}$ and comparing order by order in $\epsilon$, we can read off the correction to the eikonal resonances arising form the exterior spectral problem. In the $\epsilon\to0$ limit we recover the eikonal QNM frequencies of an extremal Reissner-Nordstr\"om black hole of mass $2M$. For small but finite black hole separations, the real part of the frequency decreases while the damping rate increases. 

Remarkably, both the real and imaginary parts of the frequencies in Eq.~\eqref{eq:w-QNM} coincide with those of the eikonal  resonances associated with the $D$-orbit obtained through the BNF analysis in Eq.~\eqref{freqsmallD}, upon identifying the quantum numbers $l$ and $k$.

This identification is natural in the $\epsilon\to0$ limit, where the spherical symmetry of the Reissner-Nordstr\"om spacetime is recovered, and the mode mixing in the scalar perturbation vanishes. The agreement between these two independent approaches establishes a correspondence between the local dynamics of the $D$-orbit and the eikonal resonance spectrum of the effective exterior wave equation, to the perturbative order considered here. Our analysis suggests that, for sufficiently small black hole separations, the resonances associated with the $D$-orbit characterize the early time exterior response of the MP spacetime.

However, does the exterior spectrum approximate a branch of the global QNM spectrum? To address this question, it is instructive to compare the resonance frequencies of the $D$-orbit with the corresponding QNM frequencies of the extremal Reissner-Nordstr\"om black hole of mass $2M$, which are the zeroth order contribution in $\epsilon$ in Eq.~\eqref{eq:w-QNM}. 

At leading eikonal order, the spacing between successive extremal Reissner-Nordstr\"om frequencies at fixed overtone number $n$ is~\footnote{For $a=0$, $k$ is identified with the quantum number $l$.} 
\begin{equation}   \Delta\omega_{kn}^{\mathrm{RN}}\equiv   \omega_{k+1,n}^{\mathrm{RN}}
    -\omega_{kn}^{\mathrm{RN}}
    \simeq\frac{1}{8M}\,.
\end{equation}
Comparing the displacement of the resonance frequencies of the $D$-orbit from their corresponding extremal Reissner-Nordstr\"om values with the spacing between successive extremal Reissner-Nordstr\"om frequencies, we obtain
\begin{align}
    \frac{\left|\omega_{kn}^{D}-\omega_{kn}^{RN}\right|}
       {\Delta\omega_{kn}^{RN}}
  &\simeq
  \left(k+\frac12\right)
   \frac{1}{16}\,\epsilon
\end{align} in the eikonal limit and to leading order in $\epsilon$.

Requiring the displacement of the resonance frequencies to be small relative to the spacing between successive Reissner-Nordstr\"om modes thus motivates the condition  
\begin{equation}
\label{condk}
  k\,\epsilon\ll1.
\end{equation}
Taking into account the eikonal limit $k\gg1$, we identify the regime 
\begin{equation}
\label{freqregime}
    1\ll k\ll \frac{1}{\epsilon}
\end{equation}
  in which the resonances associated with the $D$-orbit remain perturbatively close to the eikonal QNM frequencies of the Reissner-Nordstr\"om spacetime. Notice that the range of frequencies becomes parametrically large in the limit $\epsilon\to 0$.

 Although the above arguments constitute a promising indication that the resonances obtained in this regime approximate a branch of the global QNM spectrum of the MP spacetime, it is far from being a proof. As such, the resonances obtained above characterize the effective exterior spectral problem and need not coincide with the poles of the global MP Green's function. Hence, the connection between the exterior and the global spectral problems remains an open question. 

A natural approach to this problem would be to employ matched asymptotic expansions, exploiting the separation of spatial scales that arises in
the small black-hole separation limit. One would solve the wave equation independently in the outer and inner regions, imposing outgoing boundary conditions at infinity and ingoing boundary conditions at the two individual horizons. Matching the solutions in the buffer region $a\ll r\ll M$, would determine the scattering information that the inner region communicates to the outer solution. Such an analysis would allow us to assess the validity of the effective non-reflecting boundary condition adopted here, and to determine whether, and to what extent, the global QNM spectrum contains a branch associated with the $D$-orbit resonances. We leave this investigation to future work.

\section{Discussion}
\label{sec:discussion}
In this paper we have investigated whether and to what extent the correspondence between the properties of unstable periodic null orbits and the eikonal QNM frequencies of isolated black holes can be extended to binary black-hole systems.  To address this question, we considered a binary system of two extremal Reissner–Nordstr\"om black holes of equal mass described by the MP solution.
Even though this is a simplified model which describes a static spacetime, it retains some of the characteristic features of more realistic black-hole binary spacetimes, such as the existence of different families of unstable periodic null orbits and the non-integrability of the geodesic equations. Thus it can serve as a toy model for understanding how to address a possible analysis of the eikonal correspondence in more realistic cases.

Among the different families of unstable periodic null orbits of the two-center MP spacetime, we considered those lying in the meridian plane. In particular, we focused our analysis on the study of the $D$-orbit which is a non-circular null periodic orbit probing the geometry of the binary as a whole. In the limit of vanishing separation, this orbit reduces to the circular photon orbit of an extremal Reissner–Nordstr\"om black hole with mass equal to the total mass of the binary. This offers the advantage that one can perform a perturbative study of the properties of the $D$-orbit in the limit of small separation between the black holes. In this regime, we derived analytical expressions for the trajectory, the orbital period and the Lyapunov exponent of the $D$-orbit up to quadratic order in the separation between the two black holes. 

In the small-separation limit, we moreover computed analytically, up to quadratic order, the eikonal resonances associated with the $D$-orbit. To do this, we employed the semiclassical BNF method to derive the resonance spectrum from the Hamiltonian dynamics in the vicinity of the periodic orbit considered here. The advantage of this method is that it does not rely on the separability of the underlying equations.
The BNF approach has previously been used in the study of QNMs of isolated black holes~\cite{Iantchenko:2014}. To the best of our knowledge, our paper provides the first application to computing eikonal resonances associated with periodic null geodesics in black-hole binaries. 

One of the main results of this paper is that, despite the non-circular nature of the $D$-orbit, its associated eikonal resonance frequencies can still be expressed in terms of its orbital frequency and Lyapunov exponent, as in the case of the light ring of a spherically symmetric black hole. We expect that, including higher-order terms in the small-separation expansion, would add corrections to the orbital frequency $\Omega_D$ and to the Lyapunov exponent $\lambda_D$, leaving the form of Eq.~\eqref{eikD}  unchanged, to leading eikonal order and as long as the assumptions stated in our computation remain valid.

To corroborate the interpretation of the resonances derived in Eq.~\eqref{eikD}, we considered the propagation of a neutral, massless scalar field in the MP spacetime. In the small-separation limit, we find that the scalar wave equation, which in general is non-separable, admits a perturbative angular decomposition that enables us to perform a standard WKB analysis, thus 
providing an independent derivation of the resonance spectrum. 
To the perturbative order considered in this paper, we find that the frequencies obtained in this way coincide with those derived using the BNF method. Moreover, the WKB analysis provides a relation between the quantum number $k$ introduced in the semiclassical quantization of the longitudinal action and the quantum number $l$ of the dominant multipole of the scalar perturbation.
We point out that, the agreement between the two complementary calculations establishes a connection between the local Hamiltonian dynamics around the $D$-orbit and the eikonal resonance spectrum of the effective exterior wave equation.

However, the relation between the frequencies that we derived and the QNM spectrum of the MP spacetime, remains an open question. In fact, differently from the case of isolated black holes, for the MP binary system it is much more complicated to relate the local properties of a periodic null orbit to the global resonant response of the spacetime, due to the 
coexistence of different families of unstable null periodic orbits.
Nonetheless, in the small-separation regime we find the interesting feature of a natural realization of a hierarchy of characteristic timescales which results, as the separation decreases, in an increasingly large propagation time between the outer region, where the $D$-orbit lies, and the region resolving the two horizons, while the damping time associated with the $D$-orbit remains finite. 
This suggests that, for suitable initial perturbations, the resonant response of the binary may be described, over a finite time interval, by the properties of the $D$-orbit, before radiation scattered back from the inner region can contribute to the signal.

A possible way to validate this interpretation could be by performing a numerical study of the time evolution of a scalar perturbation in the full MP geometry. In particular, one could investigate under which conditions the frequencies derived in this paper can be identified in the signal, how long the corresponding oscillatory behavior persists, and how the response is affected by the presence of other unstable trapping regions. 

Another appealing direction would be to extend our analysis of the scalar wave equation to the inner region and impose the appropriate boundary conditions at both horizons, with the aim of determining the global QNM spectrum.

Our numerical analysis of the $S$-, $D$- and $E$-orbits revealed a rather different behavior of their orbital parameters for different values of the separation between the black holes. It would be interesting to examine further how this affects their resonance response.

As a final remark, we would like to point out that, even though the MP spacetime is a highly idealized model of a black-hole binary, our results seem to suggest that the properties of unstable photon orbits probing the binary geometry as a whole could provide valuable insight into its collective resonant response.
It would therefore be interesting to investigate whether a similar correspondence emerges during the late inspiral of more realistic binary systems, building on the analysis of Ref.~\cite{Bernard:2019nkv}. However, this is a much more challenging case since the timescale over which the background evolves may become comparable to those characterizing the resonant response.
Moreover, the hierarchy of propagation time-scales identified here relies on the extremal nature of the MP geometry which does not necessarily persist for realistic binaries.

Understanding under which conditions the collective response of a dynamical binary can be related to the properties of its unstable photon orbits would represent a further step towards extending the physical picture underlying the eikonal correspondence to black-hole binaries.

\section*{Acknowledgments}

We are particularly indebted to Vitor Cardoso for many insightful and stimulating discussions that profoundly contributed in shaping the present work. We thank Oscar J. Dias and Maarten van de Meent for valuable comments and discussions.
A.R.M. and M.O. acknowledge support by the Center of Gravity which is a Center of Excellence funded by the Danish National Research Foundation under grant No. 184. A.R.M. is funded by the European Union (ERC grant GWSky/ 101167314). Views and opinions expressed are however those of the author(s) only and do not necessarily reflect those of the European Union or the European Research Council Executive Agency. Neither the European Union nor the granting authority can be held responsible for them. M.N. and M.O. acknowledge support from the Italian Ministry of University and Research (MUR) through the program “Dipartimenti di Eccellenza 2018-2022” (Grant SUPER-C) and from “Fondo Ricerca d’Ateneo” of the University of Perugia.
Gemini and GPT-6.1 Sol were used for the background study on the BNF method, for assistance in checking some of the computations and for text revision in some parts.
All the computations have been done by the authors. All scientific conclusions are the authors’ own.

\bibliographystyle{apsrev4-1}
\bibliography{Bibliography}

@article{Cardoso:2008bp,
    author = "Cardoso, Vitor and Miranda, Alex S. and Berti, Emanuele and Witek, Helvi and Zanchin, Vilson T.",
    title = "{Geodesic stability, Lyapunov exponents and quasinormal modes}",
    eprint = "0812.1806",
    archivePrefix = "arXiv",
    primaryClass = "hep-th",
    doi = "10.1103/PhysRevD.79.064016",
    journal = "Phys. Rev. D",
    volume = "79",
    number = "6",
    pages = "064016",
    year = "2009"
}

@article{Yang:2012he,
    author = "Yang, Huan and Nichols, David A. and Zhang, Fan and Zimmerman, Aaron and Zhang, Zhongyang and Chen, Yanbei",
    title = "{Quasinormal-mode spectrum of Kerr black holes and its geometric interpretation}",
    eprint = "1207.4253",
    archivePrefix = "arXiv",
    primaryClass = "gr-qc",
    doi = "10.1103/PhysRevD.86.104006",
    journal = "Phys. Rev. D",
    volume = "86",
    pages = "104006",
    year = "2012"
}

@article{SchutzWill,
  title={Black hole normal modes - A semianalytic approach},
  author={Bernard F. Schutz and Clifford M. Will},
  journal={The Astrophysical Journal},
  year={1985},
  volume={291},
  url={https://api.semanticscholar.org/CorpusID:123084825}
}

@article{IyerWill1,
  title = {Black-hole normal modes: A WKB approach. I. Foundations and application of a higher-order WKB analysis of potential-barrier scattering},
  author = {Iyer, Sai and Will, Clifford M.},
  journal = {Phys. Rev. D},
  volume = {35},
  issue = {12},
  pages = {3621--3631},
  numpages = {0},
  year = {1987},
  month = {Jun},
  publisher = {American Physical Society},
  doi = {10.1103/PhysRevD.35.3621},
  url = {https://link.aps.org/doi/10.1103/PhysRevD.35.3621}
}

@article{IyerWill2,
  title = {Black-hole normal modes: A WKB approach. II. Schwarzschild black holes},
  author = {Iyer, Sai},
  journal = {Phys. Rev. D},
  volume = {35},
  issue = {12},
  pages = {3632--3636},
  numpages = {0},
  year = {1987},
  month = {Jun},
  publisher = {American Physical Society},
  doi = {10.1103/PhysRevD.35.3632},
  url = {https://link.aps.org/doi/10.1103/PhysRevD.35.3632}
}

@article{Assumpcao:2018bka,
    author = "Assumpcao, Thiago and Cardoso, Vitor and Ishibashi, Akihiro and Richartz, Mauricio and Zilhao, Miguel",
    title = "{Black hole binaries: ergoregions, photon surfaces, wave scattering, and quasinormal modes}",
    eprint = "1806.07909",
    archivePrefix = "arXiv",
    primaryClass = "gr-qc",
    doi = "10.1103/PhysRevD.98.064036",
    journal = "Phys. Rev. D",
    volume = "98",
    number = "6",
    pages = "064036",
    year = "2018"
}

@article{BEckhardt_1986,
doi = {10.1088/0305-4470/19/15/020},
url = {https://doi.org/10.1088/0305-4470/19/15/020},
year = {1986},
month = {oct},
publisher = {},
volume = {19},
number = {15},
pages = {2961},
author = {B Eckhardt},
title = {Birkhoff-Gustavson normal form in classical and quantum mechanics},
journal = {Journal of Physics A: Mathematical and General}
}

@article{Chaosbook,
  title   = {Chaos: Classical and Quantum},
  journal = {ChaosBook.org},
  author  = {Cvitanovi{\'c}, Predrag and Artuso, Roberto
             and Mainieri, Ronnie and Tanner, Gregor
             and Vattay, G{\'a}bor},
  url     = {https://www.chaosbook.org/version17/chapters/ChaosBook.pdf},
  year    = {2020},
  month   = jul
}

@article{Alonso:2007ts,
    author = "Alonso, Daniel and Ruiz, Antonia and Sanchez-Hernandez, Manuel",
    title = "{Escape of photons from two fixed extreme Reissner-Nordstrom black holes}",
    eprint = "gr-qc/0701052",
    archivePrefix = "arXiv",
    doi = "10.1103/PhysRevD.78.104024",
    journal = "Phys. Rev. D",
    volume = "78",
    pages = "104024",
    year = "2008"
}

@article{Chen:2022,
  title = {Eikonal quasinormal modes and photon orbits of deformed Schwarzschild black holes},
  author = {Chen, Che-Yu and Chiang, Hsu-Wen and Tsao, Jie-Shiun},
  journal = {Phys. Rev. D},
  volume = {106},
  issue = {4},
  pages = {044068},
  numpages = {18},
  year = {2022},
  month = {Aug},
  publisher = {American Physical Society},
  doi = {10.1103/PhysRevD.106.044068},
  url = {https://link.aps.org/doi/10.1103/PhysRevD.106.044068}
}

@article{Tang:2026jfw,
    author = "Tang, Ning and Tao, Zhongkai",
    title = "{Long lived QNM for multiple black holes}",
    eprint = "2611.24063",
    archivePrefix = "arXiv",
    primaryClass = "gr-qc",
    month = "11",
    year = "2026"
}

@book{wasow1965asymptotic,
  author    = {Wasow, Wolfgang},
  ignored_title     = {Asymptotic Expansions for Ordinary Differential Equations},
  series    = {Pure and Applied Mathematics},
  volume    = {XIV},
  publisher = {John Wiley \& Sons},
  address   = {New York},
  year      = {1965}
}

@article{Majumdar:1947,
  title = {A Class of Exact Solutions of Einstein's Field Equations},
  author = {Majumdar, Sudhansu Datta},
  journal = {Phys. Rev.},
  volume = {72},
  issue = {5},
  pages = {390--398},
  numpages = {0},
  year = {1947},
  month = {Sep},
  publisher = {American Physical Society},
  doi = {10.1103/PhysRev.72.390},
  url = {https://link.aps.org/doi/10.1103/PhysRev.72.390}
}

@article{Papapetrou:1945,
 ISSN = {00358975},
 URL = {http://www.jstor.org/stable/20488481},
 author = {A. Papapetrou},
 journal = {Proceedings of the Royal Irish Academy. Section A: Mathematical and Physical Sciences},
 pages = {191--204},
 publisher = {Royal Irish Academy},
 title = {A Static Solution of the Equations of the Gravitational Field for an Arbitary Charge-Distribution},
 urldate = {2026-11-25},
 volume = {51},
 year = {1945}
}

@article{Hartle:1972ya,
    author = "Hartle, J. B. and Hawking, S. W.",
    title = "{Solutions of the Einstein-Maxwell equations with many black holes}",
    doi = "10.1007/BF01645696",
    journal = "Commun. Math. Phys.",
    volume = "26",
    pages = "87--101",
    year = "1972"
}

@article{Carpintero_2020,
   title={The Lyapunov exponents and the neighbourhood of periodic orbits},
   volume={495},
   ISSN={1365-2966},
   url={http://dx.doi.org/10.1093/mnras/staa1227},
   DOI={10.1093/mnras/staa1227},
   number={2},
   journal={Monthly Notices of the Royal Astronomical Society},
   publisher={Oxford University Press (OUP)},
   author={Carpintero, D D and Muzzio, J C},
   year={2020},
   month=May, pages={1608–1612} }

@article{Bernard:2019nkv,
    author = "Bernard, Laura and Cardoso, Vitor and Ikeda, Taishi and Zilh{\~a}o, Miguel",
    title = "{Physics of black hole binaries: Geodesics, relaxation modes, and energy extraction}",
    eprint = "1905.05204",
    archivePrefix = "arXiv",
    primaryClass = "gr-qc",
    doi = "10.1103/PhysRevD.100.044002",
    journal = "Phys. Rev. D",
    volume = "100",
    number = "4",
    pages = "044002",
    year = "2019"
}

@article{Cardoso:2021qqu,
    author = "Cardoso, Vitor and Foschi, Arianna",
    title = "{Geodesic structure and quasinormal modes of a tidally perturbed spacetime}",
    eprint = "2106.06551",
    archivePrefix = "arXiv",
    primaryClass = "gr-qc",
    doi = "10.1103/PhysRevD.104.024004",
    journal = "Phys. Rev. D",
    volume = "104",
    number = "2",
    pages = "024004",
    year = "2021"
}

@article{Giataganas:2026gkl,
    author = "Giataganas, Dimitrios and Kehagias, Alex and Riotto, Antonio",
    title = "{The Schwarzschild Black Hole in an External Gravitational Tidal Field: the Quasinormal Spectrum}",
    eprint = "2608.21797",
    archivePrefix = "arXiv",
    primaryClass = "gr-qc",
    month = "8",
    year = "2026"
}

@article{Yurtsever:1995,
  title = {Geometry of chaos in the two-center problem in general relativity},
  author = {Yurtsever, Ulvi},
  journal = {Phys. Rev. D},
  volume = {52},
  issue = {6},
  pages = {3176--3183},
  numpages = {0},
  year = {1995},
  month = {Sep},
  publisher = {American Physical Society},
  doi = {10.1103/PhysRevD.52.3176},
  url = {https://link.aps.org/doi/10.1103/PhysRevD.52.3176}
}

@article{Shipley:2016,
doi = {10.1088/0264-9381/33/17/175001},
url = {https://doi.org/10.1088/0264-9381/33/17/175001},
year = {2016},
month = {aug},
publisher = {IOP Publishing},
volume = {33},
number = {17},
pages = {175001},
author = {Shipley, Jake O and Dolan, Sam R},
title = {Binary black hole shadows, chaotic scattering and the Cantor set},
journal = {Classical and Quantum Gravity}
}

@article{Cocco:2026lkr,
    author = "Cocco, Marta and Grignani, Gianluca and Harmark, Troels and Orselli, Marta and Pere{\~n}iguez, David and van de Meent, Maarten",
    title = "{Tidal perturbations of an extreme mass ratio inspiral around a Kerr black hole}",
    eprint = "2601.00954",
    archivePrefix = "arXiv",
    primaryClass = "gr-qc",
    doi = "10.1088/1361-6382/ae80b6",
    journal = "Class. Quant. Grav.",
    volume = "43",
    number = "14",
    pages = "145005",
    year = "2026"
}

@article{Grilli:2024fds,
    author = "Grilli, Elisa and Orselli, Marta and Pere{\~n}iguez, David and Pica, Daniele",
    title = "{Charged binaries in gravitational tides}",
    eprint = "2411.08089",
    archivePrefix = "arXiv",
    primaryClass = "gr-qc",
    doi = "10.1088/1475-7516/2025/02/028",
    journal = "JCAP",
    volume = "02",
    pages = "028",
    year = "2025"
}

@article{Camilloni:2023rra,
    author = "Camilloni, Filippo and Grignani, Gianluca and Harmark, Troels and Oliveri, Roberto and Orselli, Marta and Pica, Daniele",
    title = "{Tidal deformations of a binary system induced by an external Kerr black hole}",
    eprint = "2301.04879",
    archivePrefix = "arXiv",
    primaryClass = "gr-qc",
    doi = "10.1103/PhysRevD.107.084011",
    journal = "Phys. Rev. D",
    volume = "107",
    number = "8",
    pages = "084011",
    year = "2023"
}

@article{Shoom:2015slu,
    author = "Shoom, Andrey A. and Walsh, Cole and Booth, Ivan",
    title = "{Geodesic motion around a distorted static black hole}",
    eprint = "1512.01566",
    archivePrefix = "arXiv",
    primaryClass = "gr-qc",
    doi = "10.1103/PhysRevD.93.064019",
    journal = "Phys. Rev. D",
    volume = "93",
    number = "6",
    pages = "064019",
    year = "2016"
}

@article{Shoom:2017ril,
    author = "Shoom, Andrey A.",
    title = "{Metamorphoses of a photon sphere}",
    eprint = "1708.00019",
    archivePrefix = "arXiv",
    primaryClass = "gr-qc",
    doi = "10.1103/PhysRevD.96.084056",
    journal = "Phys. Rev. D",
    volume = "96",
    number = "8",
    pages = "084056",
    year = "2017"
}

@article{Grover:2018tbq,
    author = "Grover, Jai and Kunz, Jutta and Nedkova, Petya and Wittig, Alexander and Yazadjiev, Stoytcho",
    title = "{Multiple shadows from distorted static black holes}",
    eprint = "1802.03062",
    archivePrefix = "arXiv",
    primaryClass = "gr-qc",
    doi = "10.1103/PhysRevD.97.084024",
    journal = "Phys. Rev. D",
    volume = "97",
    number = "8",
    pages = "084024",
    year = "2018"
}

@article{Chandrasekhar1989,
  author  = {Chandrasekhar, Subrahmanyan},
  title   = {The two-centre problem in general relativity: the scattering of radiation by two extreme {Reissner--Nordstr{\"o}m} black-holes},
  journal = {Proceedings of the Royal Society of London. A. Mathematical and Physical Sciences},
  year    = {1989},
  volume  = {421},
  number  = {1861},
  pages   = {227--258},
  doi     = {10.1098/rspa.1989.0010},
  url     = {https://doi.org/10.1098/rspa.1989.0010}
}

@article{Kokkotas:1999bd,
    author = "Kokkotas, Kostas D. and Schmidt, Bernd G.",
    title = "{Quasinormal modes of stars and black holes}",
    eprint = "gr-qc/9909058",
    archivePrefix = "arXiv",
    doi = "10.12942/lrr-1999-2",
    journal = "Living Rev. Rel.",
    volume = "2",
    pages = "2",
    year = "1999"
}

@article{Berti:2009kk,
    author = "Berti, Emanuele and Cardoso, Vitor and Starinets, Andrei O.",
    title = "{Quasinormal modes of black holes and black branes}",
    eprint = "0905.2975",
    archivePrefix = "arXiv",
    primaryClass = "gr-qc",
    doi = "10.1088/0264-9381/26/16/163001",
    journal = "Class. Quant. Grav.",
    volume = "26",
    pages = "163001",
    year = "2009"
}

@article{Regge:1957td,
    author = "Regge, Tullio and Wheeler, John A.",
    title = "{Stability of a Schwarzschild singularity}",
    doi = "10.1103/PhysRev.108.1063",
    journal = "Phys. Rev.",
    volume = "108",
    pages = "1063--1069",
    year = "1957"
}

@article{Zerilli:1970se,
    author = "Zerilli, Frank J.",
    title = "{Effective potential for even parity Regge-Wheeler gravitational perturbation equations}",
    doi = "10.1103/PhysRevLett.24.737",
    journal = "Phys. Rev. Lett.",
    volume = "24",
    pages = "737--738",
    year = "1970"
}

@article{Chandrasekhar:1975zza,
    author = "Chandrasekhar, S. and Detweiler, Steven L.",
    title = "{The quasi-normal modes of the Schwarzschild black hole}",
    doi = "10.1098/rspa.1975.0112",
    journal = "Proc. Roy. Soc. Lond. A",
    volume = "344",
    pages = "441--452",
    year = "1975"
}

@article{Leaver:1986gd,
    author = "Leaver, Edward W.",
    title = "{Spectral decomposition of the perturbation response of the Schwarzschild geometry}",
    doi = "10.1103/PhysRevD.34.384",
    journal = "Phys. Rev. D",
    volume = "34",
    pages = "384--408",
    year = "1986"
}

@article{Leaver:1986vnb,
    author = "Leaver, E. W.",
    title = "{Solutions to a generalized spheroidal wave equation: Teukolsky{\textquoteright}s equations in general relativity, and the two-center problem in molecular quantum mechanics}",
    doi = "10.1063/1.527130",
    journal = "J. Math. Phys.",
    volume = "27",
    number = "5",
    pages = "1238",
    year = "1986"
}

@article{osti_4677534,
  author       = {Goebel, C J},
  title        = {COMMENTS ON THE VIBRATIONS OF A BLACK HOLE.},
  doi          = {10.1086/180898},
  url          = {https://www.osti.gov/biblio/4677534},
  journal      = {Astrophys. J. 172:  No. 3, L95-6(15 Mar 1972).},
  issn         = {ISSN ASJOA},
  place        = {Country unknown/Code not available},
  year         = {1972},
  month        = {01}
  }

@article{Dolan:2009nk,
    author = "Dolan, Sam R. and Ottewill, Adrian C.",
    editor = "Uranga, A. M.",
    title = "{On an Expansion Method for Black Hole Quasinormal Modes and Regge Poles}",
    eprint = "0908.0329",
    archivePrefix = "arXiv",
    primaryClass = "gr-qc",
    doi = "10.1088/0264-9381/26/22/225003",
    journal = "Class. Quant. Grav.",
    volume = "26",
    pages = "225003",
    year = "2009"
}

@article{Dolan:2010wr,
    author = "Dolan, Sam R.",
    title = "{The Quasinormal Mode Spectrum of a Kerr Black Hole in the Eikonal Limit}",
    eprint = "1007.5097",
    archivePrefix = "arXiv",
    primaryClass = "gr-qc",
    doi = "10.1103/PhysRevD.82.104003",
    journal = "Phys. Rev. D",
    volume = "82",
    pages = "104003",
    year = "2010"
}

@book{Chandrasekhar:1985kt,
    author = "Chandrasekhar, Subrahmanyan",
    ignored_title = "{The mathematical theory of black holes}",
    isbn = "978-0-19-850370-5",
    year = "1985"
}

@ARTICLE{Gustavson1966,
       author = {{Gustavson}, F.~G.},
        title = "{Oil constructing formal integrals of a Hamiltonian system near ail equilibrium point}",
      journal = {\aj},
         year = 1966,
        month = oct,
       volume = {71},
        pages = {670},
          doi = {10.1086/110172},
       adsurl = {https://scixplorer.org/abs/1966AJ.....71..670G}
}

@book{birkhoff1927dynamical,
  ignored_title={Dynamical Systems},
  author={Birkhoff, G.D.},
  isbn={9780821810095},
  lccn={28028411},
  series={American Mathematical Society / Providence, Estados Unidos},
  url={https://books.google.dk/books?id=ygmWAwAAQBAJ},
  year={1927},
  publisher={American Mathematical Society}
}

@article{Waalkens_2007,
   title={Wigner’s dynamical transition state theory in phase space: classical and quantum},
   volume={21},
   ISSN={1361-6544},
   url={http://dx.doi.org/10.1088/0951-7715/21/1/R01},
   DOI={10.1088/0951-7715/21/1/r01},
   number={1},
   journal={Nonlinearity},
   publisher={IOP Publishing},
   author={Waalkens, Holger and Schubert, Roman and Wiggins, Stephen},
   year={2007},
   month=Dec, pages={R1–R118} }

@article{vandeMeent:2017zgy,
    author = "van de Meent, M.",
    editor = "Giardini, Domencio and Jetzer, Philippe",
    title = "{Modelling EMRIs with gravitational self-force: a status report}",
    doi = "10.1088/1742-6596/840/1/012022",
    journal = "J. Phys. Conf. Ser.",
    volume = "840",
    number = "1",
    pages = "012022",
    year = "2017"
}

@book{goldstein1950classical,
  title={Classical Mechanics},
  author={Goldstein, H.},
  lccn={lc50007669},
  series={A-W series in advanced physics},
  url={https://books.google.dk/books?id=ZfRQAAAAMAAJ},
  year={1950},
  publisher={Addison-Wesley Press}
}

@article{Ferrari:1984zz,
    author = "Ferrari, Valeria and Mashhoon, Bahram",
    title = "{New approach to the quasinormal modes of a black hole}",
    doi = "10.1103/PhysRevD.30.295",
    journal = "Phys. Rev. D",
    volume = "30",
    pages = "295--304",
    year = "1984"
}

@article{Decanini:2010fz,
    author = "Decanini, Yves and Folacci, Antoine and Raffaelli, Bernard",
    title = "{Unstable circular null geodesics of static spherically symmetric black holes, Regge poles and quasinormal frequencies}",
    eprint = "1002.0121",
    archivePrefix = "arXiv",
    primaryClass = "gr-qc",
    doi = "10.1103/PhysRevD.81.104039",
    journal = "Phys. Rev. D",
    volume = "81",
    pages = "104039",
    year = "2010"
}

@article{Onozawa:1995vu,
    author = "Onozawa, Hisashi and Mishima, Takashi and Okamura, Takashi and Ishihara, Hideki",
    title = "{Quasinormal modes of maximally charged black holes}",
    eprint = "gr-qc/9603021",
    archivePrefix = "arXiv",
    reportNumber = "TIT-HEP-311, COSMO-61",
    doi = "10.1103/PhysRevD.53.7033",
    journal = "Phys. Rev. D",
    volume = "53",
    pages = "7033--7040",
    year = "1996"
}

@article{Iantchenko:2014,
    author = "Iantchenko, Alexei",
    title = "{Quasi-normal modes for de Sitter-Reissner-Nordstr{\"o}m black holes}",
    eprint = "1407.3654",
    archivePrefix = "arXiv",
    primaryClass = "math-ph",
    doi = "10.4310/MRL.2017.v24.n1.a5",
    journal = "Math. Res. Lett.",
    volume = "24",
    number = "1",
    pages = "83--117",
    year = "2017"
}

@book{gradshteyn2015,
  author    = {Gradshteyn, I. S. and Ryzhik, I. M.},
  editor    = {Zwillinger, Daniel and Moll, Victor},
  ignored_title     = {Table of Integrals, Series, and Products},
  edition   = {8th},
  publisher = {Academic Press},
  address   = {Amsterdam},
  year      = {2015},
  isbn      = {978-0-12-384933-5},
  doi       = {10.1016/C2010-0-64839-5}
}

@article{PhysRevD.37.3378,
  title = {Black-hole normal modes: A WKB approach. III. The Reissner-Nordstr\"om black hole},
  author = {Kokkotas, Kostas D. and Schutz, Bernard F.},
  journal = {Phys. Rev. D},
  volume = {37},
  issue = {12},
  pages = {3378--3387},
  numpages = {0},
  year = {1988},
  month = {Jun},
  publisher = {American Physical Society},
  doi = {10.1103/PhysRevD.37.3378},
  url = {https://link.aps.org/doi/10.1103/PhysRevD.37.3378}
}

@article{Contopoulos:1991,
    author  = {Contopoulos, George},
    title   = {Periodic orbits and chaos around two fixed black holes. {II}},
    journal = {Proc. Roy. Soc. Lond. A},
    volume  = {435},
    number  = {1895},
    pages   = {551--562},
    year    = {1991},
    doi     = {10.1098/rspa.1991.0160}
}

@article{Authors:2026fov,
    author = "Authors, Additional",
    collaboration = "LIGO Scientific, VIRGO, KAGRA",
    title = "{GWTC-6.0: Observations Up to the End of the Fourth LIGO-Virgo-KAGRA Observing Run}",
    eprint = "2612.23563",
    archivePrefix = "arXiv",
    primaryClass = "gr-qc",
    reportNumber = "LIGO-P2600202",
    month = "12",
    year = "2026"
}

\appendix


\section{BNF method for an extremal Reissner-Nordstr\"om black hole in the eikonal limit}
To confirm the validity of the BNF method, here we apply it to the derivation of the QNM spectrum for an extremal Reissner-Nordstr\"om black hole of mass $M$ and charge $|Q|=M$ in the eikonal limit, showing that we recover the known result obtained with the standard WKB approach~\cite{PhysRevD.37.3378}. We choose to show the procedure for the extremal Reissner-Nordstr\"om case, but it is straightforward to show it in the more familiar case of a Schwarzschild black hole where one recovers the results of Ref.~\cite{Cardoso:2008bp}.

The  metric in quasi-spherical coordinates is written as 
\begin{align}
ds^2&=-\Delta(r)dt^2+\Delta^{-1}(r)dr^2+r^2d\Omega^2\,,\\ \Delta(r)&\equiv \left(1-\frac{M}{r}\right)^2\,.
\end{align}
The Lagrangian of a massless particle moving along a geodesic in this background is
\begin{align}
 \label{eq:lag-extr-RN}
    2\mathcal{L}^{\text{RN}}&=-\Delta(r)\dot{t}^2+\Delta^{-1}(r)\dot{r}^2+r^2\dot{\theta}^2+r^2\sin^2\theta \dot{\phi}^2\\
    &=0\,.\nonumber
\end{align}
Since the Lagrangian does not depend on $t$ and $\phi$, their conjugate momenta are constants of motion. So we introduce
\begin{align*}
        p_t&=-\Delta(r)\dot{t}\equiv -E=\text{const.}\,,\\
        p_\phi&=r^2\sin^2\theta\dot{\phi}\equiv L_z=\text{const.}
\end{align*}
We now restrict the dynamics to the equatorial plane $\theta=\pi/2$ ($\dot{\theta}=0,\,p_\theta=0$), without loss of generality. Therefore, Eq.~\eqref{eq:lag-extr-RN} gives
\begin{equation}
    \dot{r}^2=E^2-\Delta(r)\frac{L_z^2}{r^2}\,,
\end{equation}
and imposing the circular orbit condition $\Ddot{r}=\dot{r}=0$ locates a light ring at $r=2M$.
The Hamiltonian for geodesic motion of massless particles in the equatorial plane is~~\footnote{We replaced $L_z$ with $L$ because in the equatorial plane the $z$-component of the angular momentum corresponds to the total angular momentum itself. Note that here $L$ denotes the angular momentum and should not be confused with the evolution matrix ${\bf L}$.}
\begin{equation}
2\mathcal{H}^{\text{RN}}=-\Delta^{-1}(r)E^2+\Delta(r)p_r^2+\frac{L^2}{r^2}=0\,.\label{eq:ham-extr-RN}
\end{equation}
Solving for $E$ gives the effective Hamiltonian $\mathcal{H}_{\text{eff}}$
\begin{equation}
    E\equiv \mathcal{H}_{\text{eff}}=\sqrt{\Delta^2(r)p_r^2+\Delta(r)\frac{L^2}{r^2}}\,,
\end{equation}
that we can express in terms of the transverse canonical coordinates
\begin{equation}
    \label{eq:rescaled_coord-RN-extr}
   x=r-2M\,,~~~ p_x=p_r\,.
\end{equation}
as
\begin{equation}
\mathcal{H}_{\text{eff}}=\sqrt{\Delta^2(x+2M)p_x^2+\Delta(x+2M)\frac{L^2}{(x+2M)^2}}\,,
\end{equation}
We now expand $\mathcal{H}_{\text{eff}}$ at second order in $x$ and $p_x$ around the light ring, i.e. $(x,p_x)=(0,0)$, which gives
\begin{equation}
    \mathcal{H}_{\text{eff}}=\frac{L}{4  M}+\frac{M}{8 L} p_x^2 - \frac{L}{16 M^3}x^2 +\mathrm{O}(\rVert x\,,p_x\lVert^3)\,,\label{eq:Heff-expanded-extr-RN}
\end{equation}
The quadratic part can be rewritten using a hyperbolic action variable $I$ as
\begin{align}
    \frac{M}{8 L} p_x^2 - \frac{L}{16 M^3}x^2 &=\frac{1}{4\sqrt{2}M}\left(\frac{P_X^2}{2}-\frac{X^2}{2}\right)\nonumber\\
    &\equiv\frac{1}{4\sqrt{2}M}I\,,
\end{align}
by rescaling the $x$ and $p_x$ coordinates as
\begin{equation}
           x={\frac{2^{1/4}M}{L^{1/2}}}X\,,
           \qquad p_x={\frac{L^{1/2}}{2^{1/4}M}}P_X\,.
\end{equation}
Therefore, the BNF of $\mathcal{H}_\text{eff}$ at $\mathrm{O}(I)$ reads 
\begin{equation}
    \mathcal{H}_{\text{eff}}=\frac{L}{4 M}+\frac{1}{4 \sqrt{2} M}I\,.\label{eq:Heff-BNF-RN-extr}
\end{equation}
We now quantize the angular momentum $L$ in the usual way, while the quantization rule for the action variable $I$ follows from that of a 1D harmonic oscillator with angular frequency $-i$. We have~\footnote{The reason why there is a minus sign in the quantization rule for $I$ can be understood from the fact that if we apply the complex rotation 
\begin{equation*}
    x\to x'=e^{-i\pi/4}x~,~~
p_x\to p_x'=e^{i\pi/4}p_x
\end{equation*}
then 
the quadratic part of $\mathcal{H}_{\text{eff}}$ becomes that of a standard 1D harmonic oscillator.
This would produce the canonical quantization rule $I'=\hbar (n+1/2)$ for the action variable $I'=iI$, thus leading to Eq.~\eqref{eq:I-quant-RN}.}
\begin{alignat}{2}
    L^2&=\hbar^2l(l+1)\,,\quad &l&=0,1,\dots\\
    \rightarrow L&\sim \hbar\left(l+\frac{1}{2}\right)\,\,&(l&\gg 1)\,,\\
    I&=-i\hbar \left(n+\frac{1}{2}\right)\,,\quad &n&=0,1,\dots\label{eq:I-quant-RN}
\end{alignat}
and by setting $E=\hbar \omega$ we derive the frequency spectrum
\begin{equation}
    \omega_{ln}=\frac{1}{4 M}\left(l+\frac{1}{2}\right)-i\frac{1}{4\sqrt{2} M}\left(n+\frac{1}{2}\right)\,.
\end{equation}
We see that, by taking the semiclassical limit $l\gg 1$, we obtain the same expression for the QNM spectrum of an extremal Reissner-Nordstr\"om black hole as computed in~\cite{PhysRevD.37.3378}, using the standar WKB method.

It is worth noticing that the $-i$ factor appearing in the quantization of the action variable $I$ is due to the fact that we are considering an unstable orbit.
\end{document}